\documentclass[10pt,american,preprint, aps, nofootinbib]{revtex4-1}
\usepackage[T1]{fontenc}
\usepackage[utf8]{inputenc}
\usepackage{babel}
\usepackage{booktabs}
\usepackage{amsmath}
\usepackage{amssymb}
\usepackage{graphicx}
\usepackage[pdfusetitle,
 bookmarks=true,bookmarksnumbered=false,bookmarksopen=false,
 breaklinks=false,pdfborder={0 0 1},backref=false,colorlinks=false]
 {hyperref}

\makeatletter

\providecommand{\tabularnewline}{\\}

\usepackage{graphicx}
\usepackage{amsmath,amssymb}
\usepackage{booktabs}

\makeatother

\begin{document}
\title{Back-reaction and the endpoint of black hole evaporation in four dimensions}
\author{David A. Lowe}
\affiliation{Department of Physics, Brown University, Providence, RI 02912, USA}
\author{Lárus Thorlacius}
\affiliation{Science Institute, University of Iceland, Dunhaga 3, 107 Reykjavík,
Iceland}
\begin{abstract}
We study the back-reaction of Hawking radiation in four-dimensional
anomaly induced gravity with the leading conformally invariant correction.
Using a spherically symmetric ansatz, we numerically solve the full
nonlinear fourth-order partial differential equations for the metric
and two auxiliary scalar fields. We derive a finite expression for
the energy at future null infinity as a function of retarded time.
The luminosity agrees with the adiabatic prediction for much of the
evaporation but remains finite and positive as the energy passes through
zero. We discuss a possible thunderpop in which additional matter
mediates a transition to a flat exterior over a finite interval of
retarded time, terminating the Hawking radiation. If, instead, we
continue the unmodified evolution the apparent horizon recedes to
a minimum radius nearly independent of the initial mass and subsequently
expands. If the late time scaling persists, future null infinity ends
in a thunderbolt singularity at finite retarded time, with unbounded
tidal forces at ever increasing radii.
\end{abstract}
\maketitle

\section{Introduction}

In a recent paper \citep{Lowe:2026kvi} we studied the formation and
evaporation of a black hole in four-dimensional anomaly induced gravity.
We found that the apparent horizon initially recedes but then reverses
direction and expands to large radius. This behavior is difficult
to reconcile with the usual adiabatic description of Hawking evaporation
\citep{HAWKING_1974,Hawking1975}. In this approximation one can infer
the mass of a spherically symmetric black hole either from the area
of its apparent horizon or by subtracting the energy carried off by
the radiation from the initial mass. The adiabatic approximation thus
predicts that this area decreases as long as the luminosity is positive.

In our earlier work we calculated the Hawking flux from the Riegert
action \citep{RIEGERT198456}, first on a Schwarzschild background
\citep{Lowe:2025bxl} and subsequently in the geometry of a collapsing
null shell \citep{Lowe:2025tik}. The paper \citep{Lowe:2026kvi}
included full nonlinear back-reaction but, due to computational limitations,
presented only a particular example in the parameter space of physical
couplings.

In the present paper we include the leading conformally invariant
correction to the Riegert action, which allows for a positive Hawking
flux for ordinary scalar matter \citep{Balbinot:1999ri,Mottola:2006ew,Liu:2025xfu}.
The local form of the action involves two auxiliary scalar fields,
considerably simplifying the calculation of back-reaction compared
with evolving matter two-point functions \citep{Lowe:2022tun}. We
consider a wider class of states parametrized by the values $\Phi_{0}$
and $\chi_{0}$ of the auxiliary fields, taken to be constant at past
null infinity. These constants leave the flux on a fixed Schwarzschild
background unchanged but affect the stability of the dynamical geometry.
We also improve the treatment of the junction conditions across the
ingoing shell by including the higher derivative induced couplings.

For couplings giving a positive Hawking flux we again find that the
apparent horizon reverses direction. At fixed $\Phi_{0}$ and $\chi_{0}$
the minimum radius is nearly independent of the initial mass. We can
no longer infer the radiated energy from the area of the apparent
horizon. Instead, we derive the energy at future null infinity directly
from the effective action and show that it is finite while the Misner-{}-Sharp
mass contains a term linear in radius.

For much of the evaporation the luminosity agrees well with the adiabatic
prediction. Extrapolating the inverse square law to zero mass would
give an infinite luminosity at finite retarded time. In our numerical
solutions a black hole formed by the collapse of a shell of mass $M$
is still radiating at a finite positive rate when an energy $M$ has
radiated to infinity.

The first zero of the remaining energy at future null infinity is
a natural point at which to consider a transition to flat spacetime.
There is a precedent in two-dimensional dilaton gravity \citep{Callan:1992rs}
with the back-reaction of conformal matter described by the Polyakov
action \citep{POLYAKOV1981207}. The receding apparent horizon meets
the curvature singularity in finite time \citep{Lowe:1992ed,Piran:1993tq}.
In the soluble model of Russo, Susskind and Thorlacius \citep{Russo:1992ax}
the evaporating solution is joined to the vacuum across a weak outgoing
shock, the so-called thunderpop. In our four-dimensional model the
auxiliary field equations rule out a direct junction across an ordinary
matter shell to flat space with constant auxiliary fields. We consider
a thunderpop of finite duration in which additional matter mediates
the transition to a flat exterior. 

While the thunderpop is a potentially viable endpoint to the evaporation
process, for completeness, we analyze what happens if evaporation
continues without additional matter, when the remaining energy becomes
negative in our prescription. As in two-dimensional models \citep{Ashtekar:2010hx,Ashtekar:2008jd},
the sign of the energy at late times depends on its precise definition,
however the geometry is independent of this choice. In particular,
the receding apparent horizon approaches a minimum area that is largely
independent of the initial black hole mass before bouncing back to
larger values. The expanding branch of the apparent horizon is spacelike
and appears to approach an outgoing null ray. If the observed scaling
persists, the tidal forces encountered by ingoing light rays just
before they cross this ray grow without bound as the crossing radius
increases, while the Kretschmann scalar remains bounded (a qualitatively
different result from \citep{Lowe:2026kvi} ). Future null infinity
would then end at finite retarded time in a singularity reminiscent
of the thunderbolt proposed by Hawking and Stewart \citep{Hawking:1992ti}.

\section{Two-scalar effective action}

To obtain the Hawking luminosity at fixed trace anomaly we use the
local action of \citep{Liu:2025xfu} with two auxiliary scalar fields
$\Phi$ and $\chi$. The coefficients $a,b,c$ specify the anomaly
and $f$ sets the strength of the conformally invariant correction.

We work in Planck units with metric $g_{ab}$ of signature $(-,+,+,+)$
and determinant $g$. For the four-dimensional metric connection $\nabla^{(4)}_{a}$
and any vector $V^{a}$, our curvature convention is $[\nabla^{(4)}_{c},\nabla^{(4)}_{d}]V^{a}=R^{a}{}_{bcd}V^{b}$.
We denote the connection coefficients by $\Gamma^{a}_{bc}$ and write
$R_{ab}=R^{c}{}_{acb}$, $R_{4}=g^{ab}R_{ab}$ and $\Box_{4}=\nabla^{(4)a}\nabla^{(4)}_{a}$.
We write $C^{2}=C_{abcd}C^{abcd}$ for the square of the Weyl tensor,
$E_{4}$ for the Euler density and $\mathcal{K}[\psi]$ for the kinetic
term of a scalar $\psi$. The action is 
\begin{align}
S={} & \int d^{4}x\,\sqrt{-g}\,\bigg\{\frac{R_{4}}{16\pi}+\frac{1}{192\pi^{2}}\left(c-\frac{2b}{3}\right)R^{2}_{4}-b\mathcal{K}[\Phi]-\mathcal{K}[\chi]\nonumber \\
 & \hspace{15mm}+\frac{\Phi}{8\pi}\left[aC^{2}+b\left(E_{4}-\frac{2}{3}\Box_{4}R_{4}\right)\right]+f\chi C^{2}\bigg\}.\label{eq:action}
\end{align}
 In terms of the curvature and the derivatives of $\psi$ we have
\begin{align}
\mathcal{K}[\psi] & =\frac{1}{2}(\Box_{4}\psi)^{2}+\frac{1}{3}R_{4}(\nabla^{(4)}\psi)^{2}-R^{ab}\nabla^{(4)}_{a}\psi\nabla^{(4)}_{b}\psi,\nonumber \\
C^{2} & =R_{abcd}R^{abcd}-2R_{ab}R^{ab}+\frac{1}{3}R^{2}_{4},\nonumber \\
E_{4} & =R_{abcd}R^{abcd}-4R_{ab}R^{ab}+R^{2}_{4}.\label{eq:defs}
\end{align}
 Both scalar equations involve the conformally covariant fourth-order
operator $\Delta_{4}$ \citep{RIEGERT198456,Paneitz_2008}. Varying
$\Phi$ and $\chi$ gives 
\begin{align}
b\Delta_{4}\Phi & =\frac{1}{8\pi}\left[aC^{2}+b\left(E_{4}-\frac{2}{3}\Box_{4}R_{4}\right)\right],\qquad\Delta_{4}\chi=fC^{2},\label{eq:fields}\\
\Delta_{4} & =\Box^{2}_{4}+2R^{ab}\nabla^{(4)}_{a}\nabla^{(4)}_{b}-\frac{2}{3}R_{4}\Box_{4}+\frac{1}{3}(\nabla^{(4)a}R_{4})\nabla^{(4)}_{a}.\label{eq:paneitz}
\end{align}
 We include the metric variation of all terms other than the Einstein
term in the induced stress tensor $\langle T_{ab}\rangle$ \citep{Liu:2025xfu}.
Writing $G_{ab}=R_{ab}-g_{ab}R_{4}/2$ for the Einstein tensor and
using \eqref{eq:fields}, we obtain 
\begin{equation}
G_{ab}=8\pi\langle T_{ab}\rangle,\qquad\langle T^{a}{}_{a}\rangle=\frac{1}{16\pi^{2}}\left(aC^{2}+bE_{4}-c\Box_{4}R_{4}\right).\label{eq:trace}
\end{equation}

To see why $f$ drops out of the trace, choose a Green function $\Delta^{-1}_{4}$
and integrate out $\chi$. Up to surface terms its contribution to
the action is 
\begin{equation}
\Delta S=\frac{f^{2}}{2}\int d^{4}x\,\sqrt{-g}\,C^{2}\Delta^{-1}_{4}C^{2}.\label{eq:invariant}
\end{equation}
 Under a conformal rescaling, $C^{2}$ and $\Delta_{4}$ acting on
a scalar of weight zero both have weight $-4$. Thus \eqref{eq:invariant}
is conformally invariant. In its absence the stationary luminosity
on a Schwarzschild background has the sign of $b$, which is negative
for the usual low-spin matter fields.

Specifying the anomaly and the stationary luminosity still leaves
freedom in the conformally invariant part of the action. Higher order
corrections have been studied on a fixed background \citep{LiuLowe:2026corrections}.
In calculating the back-reaction we retain only the leading correction
\eqref{eq:invariant}. Its positive contribution to the luminosity
is proportional to $f^{2}$ and can reverse the sign of the outgoing
energy flux at fixed trace anomaly.

\section{Choice of state and perturbative stability}

We use two linearized problems to guide the choice of initial data.
Perturbations of flat space constrain the constant parts of the auxiliary
fields. Perturbations of Schwarzschild then give a lower bound on
the initial mass if we wish to avoid a growing gravitational mode.

\subsection{Constant modes at past null infinity}

We consider collapse of a spherical shell of mass $M$ with no other
incident radiation. In the flat region preceding the shell we set
$\Phi=\Phi_{0}$ and $\chi=\chi_{0}$. At past null infinity $\mathcal{I}^{-}$
we keep these limiting values fixed and set the coefficients of $1/r$
in both fields to zero, where $r$ is the areal radius. Since $\Delta_{4}$
annihilates constants, one can add $\Phi_{0}$ and $\chi_{0}$ to
any particular solution of \eqref{eq:fields} on a fixed geometry.
We restrict the freedom in the state to these two constant modes.

The two terms proportional to $C^{2}$ in \eqref{eq:action} have
a combined coefficient $D/(8\pi)$, where $D=a\Phi+8\pi f\chi$. Let
$D_{0}$ be the value of $D$ in the flat region. Shifting the fields
by $\Phi_{0}$ and $\chi_{0}$ changes the action, up to an Euler
invariant and a surface term, by 
\begin{equation}
\delta S=\frac{D_{0}}{8\pi}\int d^{4}x\,\sqrt{-g}\,C^{2},\qquad D_{0}=a\Phi_{0}+8\pi f\chi_{0}.\label{eq:shift}
\end{equation}
 The metric variation of the integral in \eqref{eq:shift} vanishes
on any Einstein space. In particular, the outgoing flux on a fixed
Schwarzschild background is independent of $D_{0}$. In a general
dynamical geometry the term \eqref{eq:shift} does contribute to the
back-reaction.

A change in $D_{0}$ has the same effect on the bulk equations as
adding a finite local $C^{2}$ term. For $f\ne0$ a simultaneous shift
$\delta\chi_{0}=-a\,\delta\Phi_{0}/(8\pi f)$ leaves $D_{0}$ unchanged.
At fixed local couplings and derivative data the geometry and the
departures of the fields from their initial values thus depend on
$\Phi_{0}$ and $\chi_{0}$ only through $D_{0}$.

\subsection{Perturbations of flat space}

Let $\delta R_{4}$ denote the perturbation of the Ricci scalar about
Minkowski space with constant scalar fields. The linearized trace
equation is $(\Box_{4}-2\pi/c)\delta R_{4}=0$. For $c<0$ the trace
mode is tachyonic.

The sign of $D_{0}$ enters the spin-two sector. Let $h_{ab}$ be
a transverse traceless metric perturbation. In this sector the scalar
perturbations decouple. Using $C^{2}=E_{4}+2R_{ab}R^{ab}-2R^{2}_{4}/3$
we find a massless graviton and, for $D_{0}\ne0$, a second spin-two
mode of mass squared $\mu^{2}_{2}$. The linearized equation and the
dispersion relation for the second mode of frequency $\omega$ and
wave vector $\mathbf{k}$ are 
\begin{equation}
\Box_{4}(1+4D_{0}\Box_{4})h_{ab}=0,\qquad\omega^{2}=\mathbf{k}^{2}+\mu^{2}_{2},\qquad\mu^{2}_{2}=-\frac{1}{4D_{0}}.\label{eq:flat}
\end{equation}
 For $D_{0}>0$, modes with $\mathbf{k}^{2}<1/(4D_{0})$ grow exponentially,
even far from the black hole. In particular, for $a>0$ and $\chi_{0}=0$
this occurs when $\Phi_{0}>0$. The two propagator poles have opposite
residues for either sign of $D_{0}$.

We monitor $D$ during the evolution since the 4th order characteristic
equations fail at $D=0$. To exclude exponentially growing perturbations
of flat space in both the trace and the spin-two sectors we take $c>0$
and $D_{0}<0$.

\subsection{Perturbations near the Schwarzschild horizon}

For $D_{0}<0$ a sufficiently small black hole can still be unstable.
To locate the threshold, we retain only the constant part of the Weyl
coupling in \eqref{eq:shift} and perturb a Ricci-flat metric. The
Lichnerowicz operator $\Delta_{L}$ on this background is given by
\begin{equation}
(\Delta_{L}h)_{ab}=-\Box_{4}h_{ab}-2R_{acbd}h^{cd}.
\end{equation}
 The transverse traceless equation then takes the form 
\begin{equation}
\Delta_{L}(\Delta_{L}+\mu^{2}_{2})h_{ab}=0.\label{eq:lich}
\end{equation}
 Let $r$ be the areal radius and $r_{H}=2M$ the horizon radius of
a Schwarzschild black hole of mass $M$. We write the negative eigenvalue
of $\Delta_{L}$ in the spherically symmetric sector as $-p^{2}_{c}/r^{2}_{H}$,
with $p_{c}\simeq0.87616$. The corresponding mode gives a static
solution of the second factor in \eqref{eq:lich} at $\mu^{2}_{2}r^{2}_{H}=p^{2}_{c}\simeq0.7677$.
The mode grows for smaller radii \citep{Gregory:1993vy,Lu:2017kzi}.
In terms of the critical mass $M_{\mathrm{crit}}$ the condition for
growth is 
\begin{equation}
M<M_{\mathrm{crit}},\qquad M_{\mathrm{crit}}=p_{c}\sqrt{-D_{0}}.\label{eq:mcrit}
\end{equation}

The threshold \eqref{eq:mcrit} is a property of the homogeneous gravitational
perturbations with the scalar background held fixed. On a Schwarzschild
background $C^{2}=E_{4}=48M^{2}/r^{6}$, so both equations \eqref{eq:fields}
have sources for the couplings used here. We use \eqref{eq:mcrit}
to guide the choice of initial mass. Once the hole radiates, its stability
depends on the coupled evolution of the geometry and the two fields.

For the main set of numerical solutions we take 
\begin{equation}
a=\frac{1}{4},\qquad b=-\frac{1}{12},\qquad c=10,\qquad f=\frac{1}{8\sqrt{2}\,\pi},\qquad\Phi_{0}=-240,\qquad\chi_{0}=0.\label{eq:parameters}
\end{equation}
 These give $D_{0}=-60$, $M_{\mathrm{crit}}\simeq6.79$ and a critical
Schwarzschild horizon radius $L_{c}=2M_{\mathrm{crit}}\simeq13.57$.
Making $\Phi_{0}$ more negative reduces the mass of the extra spin-two
mode and raises the threshold. Radiation can excite this mode even
for $r_{H}>L_{c}$ (Appendix \ref{app:minimum}). For the data \eqref{eq:parameters}
all three initial masses $M=10,12,14$ lie above the threshold for
growth of the homogeneous Schwarzschild mode.

\section{Energy at future null infinity}

In spherical symmetry the area and the two null expansions of a sphere
determine the Misner-{}-Sharp mass $m_{\mathrm{MS}}$ \citep{Misner:1964je}.
In terms of the areal radius $r$ and the squared norm $F$ of its
gradient we have 
\begin{equation}
m_{\mathrm{MS}}=\frac{r}{2}(1-F),\qquad F=g^{ab}\nabla^{(4)}_{a}r\nabla^{(4)}_{b}r.\label{eq:ms}
\end{equation}
 With the usual asymptotic falloff, $m_{\mathrm{MS}}$ tends to the
Bondi mass \citep{Bondi:1962px}. In the present theory it can contain
a term linear in $r$ even when very little energy has been radiated.
The term in the action responsible for this behavior also supplies
the contribution which renders the energy finite, as we will show
below.

Where $r$ increases along outgoing null rays we use $r$ and a retarded
time $U$ labeling the rays as coordinates. With $J(U,r)$ a positive
metric function and $d\Omega^{2}$ the line element on a unit two-sphere,
we write 
\begin{equation}
ds^{2}=-J^{2}F\,dU^{2}-2J\,dUdr+r^{2}d\Omega^{2},\qquad J(U,\infty)=1.\label{eq:bondi}
\end{equation}
 The condition on $J$ fixes $U$ up to an additive constant. It leaves
$F_{\infty}(U)=\lim_{r\to\infty}F(U,r)$ to be determined by the field
equations. For a smooth expansion in $x=1/r$ with finite $F_{\infty}$,
the metric $x^{2}ds^{2}$ has a regular null boundary at $x=0$. The
parameter $U$ is affine on its generators and we refer to it as Bondi
time. Each sphere of constant $U$ on this boundary is a cut of future
null infinity $\mathcal{I}^{+}$. For $F_{\infty}>0$ the proper time
$\tau_{{\rm obs}}$ of an observer at fixed large radius satisfies
$d\tau_{{\rm obs}}/dU=\sqrt{F_{\infty}}+O(r^{-1})$.

\subsection{Spherical reduction}

We first identify the term in the action responsible for the large
radius behavior of the mass. Let $\gamma_{AB}$ be the radial part
of the conformal metric in coordinates $y^{A}=(U,x)$, so that 
\begin{equation}
ds^{2}=r^{2}(\gamma_{AB}dy^{A}dy^{B}+d\Omega^{2}),\qquad\gamma_{AB}dy^{A}dy^{B}=-x^{2}J^{2}F\,dU^{2}+2J\,dUdx.
\end{equation}
 Denote the determinant of the two-dimensional metric $\gamma_{AB}$
by $\gamma$ and its Ricci scalar, covariant derivative and wave operator
by $R_{\gamma}$, $\nabla^{(\gamma)}$ and $\Box_{\gamma}$, respectively.
Set $\eta=R_{\gamma}+2$, $\sigma=\log r$ and $A_{\gamma}=1-\eta/6$.
For either scalar $\psi$ define the reduced kinetic term and its
associated operator by 
\begin{equation}
K_{\gamma}[\psi]=\tfrac{1}{2}(\Box_{\gamma}\psi)^{2}+A_{\gamma}(\nabla^{(\gamma)}\psi)^{2},\qquad P_{\gamma}\psi=\Box^{2}_{\gamma}\psi-2\nabla^{(\gamma)}_{A}(A_{\gamma}\nabla^{(\gamma)A}\psi).
\end{equation}
 Let $i$ run over $\Phi,\chi$, with $\psi_{\Phi}=\Phi$, $\psi_{\chi}=\chi$
and weights $\lambda_{\Phi}=b$, $\lambda_{\chi}=1$. Integrating
over the angles gives $S=\tfrac{1}{4}\int d^{2}y\,\sqrt{-\gamma}\,\mathcal{I}$
up to surface terms, where $\mathcal{I}$ is the reduced Lagrangian.
Separating the contribution $\mathcal{I}_{\Phi}$ of the coupling
of $\Phi$ to $E_{4}-2\Box_{4}R_{4}/3$, we obtain 
\begin{align}
\mathcal{I}={} & r^{2}\eta+6(\nabla^{(\gamma)}r)^{2}-16\pi\sum_{i}\lambda_{i}K_{\gamma}[\psi_{i}]+\mathcal{I}_{\Phi}\nonumber \\
 & +\frac{c-2b/3}{12\pi}(\eta-6\Box_{\gamma}r/r)^{2}+\frac{2}{3}(a\Phi+8\pi f\chi)\eta^{2},\label{eq:reduced}\\
\mathcal{I}_{\Phi}={} & 2b\Phi(4R_{\gamma}-\tfrac{2}{3}\Box_{\gamma}R_{\gamma}+4P_{\gamma}\sigma)\nonumber \\
\simeq{} & 2b\left[(4\Phi-\tfrac{2}{3}\Box_{\gamma}\Phi)R_{\gamma}+4\Box_{\gamma}\Phi\,\Box_{\gamma}\sigma+8A_{\gamma}\nabla^{(\gamma)}\Phi\cdot\nabla^{(\gamma)}\sigma\right].
\end{align}
 For the product of $\gamma_{AB}$ and the unit sphere the Euler density
is $4R_{\gamma}$ and the square of the Weyl tensor is $\eta^{2}/3$.
The term $4P_{\gamma}\sigma$ comes from the conformal transformation
of $\sqrt{-g}(E_{4}-2\Box_{4}R_{4}/3)$. We have integrated by parts
in the last line. Here $\simeq$ denotes equality up to a total divergence.

At fixed $U$ let $j$ and $-2B$ be the coefficients of $x$ in $J$
and $F$, respectively, and let $z_{i},s_{i},y_{i}$ be the first
three coefficients of each scalar field. We consider intervals of
$U$ on which the expansions 
\begin{equation}
J=1+jx+O(x^{2}),\quad F=F_{\infty}-2Bx+O(x^{2}),\quad\psi_{i}=z_{i}+s_{i}x+y_{i}x^{2}+O(x^{3})\label{eq:asymptotic}
\end{equation}
 can be differentiated term by term. The expansion need only hold
locally in $U$. A prime denotes $d/dU$ and a comma denotes a partial
derivative. While $\Phi_{0},\chi_{0}$ specify the initial data, $z_{i}(U)$
are the values of the fields on the cut at time $U$. We write $p_{i}=z_{i}'$
for their rates of change.

The trace equation \eqref{eq:trace} gives $R_{4}=O(x^{3})$ since
neither the curvature squared terms nor $\Box_{4}R_{4}$ contribute
at order $x^{2}$. Using 
\begin{align}
R_{4} & =x^{2}(\eta-6\Box_{\gamma}r/r),\qquad\Box_{\gamma}r/r=-x(JF)_{,x}/J,\\
JR_{\gamma} & =-\partial_{x}\left[\frac{\partial_{x}(x^{2}J^{2}F)}{J}+2\partial_{U}\log J\right]
\end{align}
 we find $\eta|_{x=0}=2(1-F_{\infty}-j')=0$. To determine $j$ we
need the $xx$ component of the reduced metric equation. Only two
terms contribute at order $x^{-3}$. The Einstein term $2r^{3}\nabla^{(\gamma)}_{x}\nabla^{(\gamma)}_{x}x$
gives the coefficient $-2j$ and the term $(8b/3)\nabla^{(\gamma)}_{x}\nabla^{(\gamma)}_{x}(\nabla^{(\gamma)}\Phi\cdot\nabla^{(\gamma)}\sigma)$
from $\mathcal{I}_{\Phi}$ gives $-16bp_{\Phi}/3$. Their sum must
vanish. Thus 
\begin{equation}
j=-\frac{8b}{3}p_{\Phi},\qquad F_{\infty}=1-j',\qquad m_{\mathrm{MS}}=\tfrac{1}{2}r(1-F)=\tfrac{1}{2}rj'+B+O(r^{-1}).\label{eq:linear}
\end{equation}
 However small $j'$ may be on a given cut, the term proportional
to $r$ eventually dominates if $j'\ne0$.

To interpret \eqref{eq:linear} geometrically, take $F_{\infty}>0$
and let $n_{{\rm rad}}$ be the outward unit radial vector in the
rest frame of an observer at fixed large radius. The derivative of
the circumference $2\pi r$ along $n_{{\rm rad}}$, divided by $2\pi$,
tends to $\sqrt{F_{\infty}}=\sqrt{1-j'}$. Thus the circumference
gradient determines the coefficient $j'/2$ of the linear term in
the Misner-{}-Sharp mass.

\subsection{The time translation charge}

To test whether the divergence in \eqref{eq:linear} enters the energy
balance we use the remaining null constraint. We vary the two-dimensional
metric before fixing the null gauge and project the resulting equation
twice along the null vector $\ell_{{\rm in}}=\partial_{U}+\tfrac{1}{2}x^{2}JF\partial_{x}$.
This vector reduces to the generator of time translations at $x=0$.
Write $\mathcal{D}_{{\rm in}}=\ell^{A}_{{\rm in}}\nabla^{(\gamma)}_{A}$
and define $\kappa_{{\rm in}}$ by $\ell^{A}_{{\rm in}}\nabla^{(\gamma)}_{A}\ell^{B}_{{\rm in}}=\kappa_{{\rm in}}\ell^{B}_{{\rm in}}$.
Then $\kappa_{{\rm in}}=J_{,U}/J+\partial_{x}(x^{2}J^{2}F)/(2J)=x+O(x^{2})$.
For any scalar $\varphi$ the projected Hessian is $H(\varphi)=\ell^{A}_{{\rm in}}\ell^{B}_{{\rm in}}\nabla^{(\gamma)}_{A}\nabla^{(\gamma)}_{B}\varphi=\mathcal{D}^{2}_{{\rm in}}\varphi-\kappa_{{\rm in}}\mathcal{D}_{{\rm in}}\varphi$.

Suppressing the common factor $1/4$, the Einstein term gives 
\begin{equation}
2r^{3}H(x)=JF_{,U}/x-\tfrac{1}{2}xJJ_{,x}F^{2}=-j''/x-2B'-jj''+O(x).
\end{equation}
 The corresponding contribution from $\mathcal{I}_{\Phi}$ is 
\begin{align}
 & 2b\left[-H(4\Phi-\tfrac{2}{3}\Box_{\gamma}\Phi)-4(\mathcal{D}_{{\rm in}}\Box_{\gamma}\sigma)\mathcal{D}_{{\rm in}}\Phi\right.\nonumber \\
 & \qquad\left.{}+\tfrac{4}{3}H(\nabla^{(\gamma)}\Phi\cdot\nabla^{(\gamma)}\sigma)\right]+O(x)\nonumber \\
 & \hspace{1cm}=j''/x+j'+\tfrac{3}{2}jj''-(j')^{2}+O(x).
\end{align}
 Here we used $\Box_{\gamma}\sigma=-F_{\infty}+O(x)$, $\Box_{\gamma}\Phi=2s_{\Phi}'+O(x)$
and $\nabla^{(\gamma)}\Phi\cdot\nabla^{(\gamma)}\sigma=-p_{\Phi}/x+jp_{\Phi}-s_{\Phi}'+O(x)$.
The terms proportional to $j''/x$ cancel. Both curvature squared
terms on the second line of \eqref{eq:reduced} give $O(x)$ in this
projection.

For either scalar, suppress the index $i$ on $\psi_{i},p_{i},s_{i}$.
The variation of $K_{\gamma}[\psi]$ gives 
\begin{align}
 & -(\mathcal{D}_{{\rm in}}\Box_{\gamma}\psi)\mathcal{D}_{{\rm in}}\psi+A_{\gamma}(\mathcal{D}_{{\rm in}}\psi)^{2}+\tfrac{1}{6}H((\nabla^{(\gamma)}\psi)^{2})\nonumber \\
 & \qquad=p^{2}-2ps''+\tfrac{1}{3}(ps)''+O(x)\nonumber \\
 & \qquad=p^{2}+2p's'+\tfrac{1}{3}(p's-5ps')'+O(x).
\end{align}
 We assign the total derivatives in the last line to the remaining
energy $\mathcal{E}$ on a cut. The outgoing luminosity $\mathcal{L}$
then satisfies the balance law $\mathcal{E}'=-\mathcal{L}$. Writing
$\Lambda_{i}=8\pi\lambda_{i}$, we find 
\begin{align}
\mathcal{E} & =B-\frac{j}{2}-\frac{jj'}{4}+\frac{1}{3}\sum_{i}\Lambda_{i}(p_{i}'s_{i}-5p_{i}s_{i}'),\label{eq:charge}\\
\mathcal{L} & =\frac{3}{4}(j')^{2}+\sum_{i}\Lambda_{i}(p^{2}_{i}+2p_{i}'s_{i}').\label{eq:lum}
\end{align}
 We normalize $\mathcal{E}=M$ on the initial cut specified in Sec.
V. The charge contains the finite part $B$ of $m_{\mathrm{MS}}$
as well as contributions from the metric and auxiliary fields. Together
they give a finite energy on every regular cut.

\subsection{Choice of surface terms}

The variation of the action provides a convenient way to specify which
total derivatives we include in the energy. After integrating over
angles, write the boundary term in $\delta S$ as $\int dU\,dx\,\partial_{A}\Theta^{A}$,
so that $\Theta^{x}$ is its radial component. Variations preserve
$r=1/x$ and $J|_{x=0}=1$. In the next two equations $\simeq$ denotes
equality at $x=0$ up to an exact variation or a total derivative
with respect to $U$.

We have $JR_{\gamma}=-2\partial_{x}\kappa_{{\rm in}}$. Define $Q=x^{2}(J\delta F+2F\delta J)$.
For the reduced Lagrangian obtained after integration by parts, write
$\mathcal{I}_{,R_{\gamma}}=\partial\mathcal{I}/\partial R_{\gamma}$.
The variation of $R_{\gamma}$ contributes $-2\mathcal{I}_{,R_{\gamma}}\delta\kappa_{{\rm in}}+(\mathcal{I}_{,R_{\gamma}})_{,x}Q$
to $4\Theta^{x}$. The Einstein term has $\mathcal{I}_{,R_{\gamma}}=r^{2}$
and gives $-2F_{\infty}\delta j$ up to an exact variation. For $\mathcal{I}_{\Phi}$
we have $\mathcal{I}_{,R_{\gamma}}=-j/x+O(1)$, giving $j\delta F_{\infty}$
since $\delta\kappa_{{\rm in}}=O(x^{2})$. The coefficient of $\delta\Box_{\gamma}\Phi$
in $\delta\mathcal{I}_{\Phi}$ at the boundary is $k_{\Phi}=2b(-2R_{\gamma}/3+4\Box_{\gamma}\sigma)|_{x=0}=8b(1/3-F_{\infty})$.
Varying $\Box_{\gamma}\Phi$ adds $k_{\Phi}\delta p_{\Phi}-k_{\Phi}'\delta z_{\Phi}$
to $4\Theta^{x}$. Together these terms give 
\begin{equation}
\tfrac{1}{4}(-2F_{\infty}\delta j+j\delta F_{\infty}+2k_{\Phi}\delta p_{\Phi})\simeq-\tfrac{3}{4}j'\delta j.
\end{equation}
 The scalar kinetic terms contribute $-\sum_{i}\Lambda_{i}(s_{i}'\delta p_{i}-s_{i}''\delta z_{i}+p_{i}\delta z_{i})$
to $\Theta^{x}$. Integrating once by parts along the boundary, we
obtain 
\begin{equation}
\Theta^{x}\simeq-\tfrac{3}{4}j'\delta j-\sum_{i}\Lambda_{i}(p_{i}\delta z_{i}+2s_{i}'\delta p_{i}).
\end{equation}
 For a time translation $\delta z_{i}=p_{i}$, $\delta p_{i}=p_{i}'$
and $\delta j=j'$. With this representative we recover $-\Theta^{x}(\partial_{U})=\mathcal{L}$,
where the minus sign arises because $x$ decreases towards infinity.

There remains an ambiguity in the definition of the energy at future
null infinity associated with the choice of finite surface terms.
Consider a finite surface correction $C_{\partial}(U)$ to the energy
on a cut, with dimensionless coefficient $\alpha_{\partial}$. In
spherical symmetry the corresponding change in the Wald-{}-Zoupas
prescription \citep{Wald:1999wa} is 
\[
\mathcal{E}\longrightarrow\mathcal{E}+C_{\partial},\qquad\mathcal{L}\longrightarrow\mathcal{L}-C_{\partial}',\qquad C_{\partial}(U)=\alpha_{\partial}\sum_{i}\Lambda_{i}p_{i}s_{i}'.
\]
 Adding $\delta C_{\partial}$ to the boundary potential leaves the
symplectic current unchanged. Both $p_{i}$ and $s_{i}'$ vanish on
stationary fields, so $\delta C_{\partial}$ vanishes there even for
a time-dependent perturbation.

Unless otherwise specified we take $\alpha_{\partial}=0$. For $\alpha_{\partial}$
of order unity the correction is small compared with the dominant
terms in \eqref{eq:charge} up to the first zero of the energy in
the evolutions of Sec. V. As the auxiliary fields and their derivatives
grow, the choice of surface terms can affect even the sign of the
energy. We therefore characterize the endpoint by the geometry, which
is independent of this choice.

\section{Collapse of a null shell}

We solve the coupled equations for the geometry and the two auxiliary
fields with the parameters \eqref{eq:parameters}. The fourth-order
terms in the field equations require some care in specifying the initial
data. A discontinuity in the curvature can introduce a derivative
of a delta function in the stress tensor of the collapsing shell.

\subsection{Initial data and numerical evolution}

We normalize the advanced time $V$ at past null infinity and set
$V=0$ on the ingoing shell. In terms of $V$ and the areal radius
$r$ we write the metric near $\mathcal{I}^{-}$ as 
\[
ds^{2}=-J^{2}_{-}F\,dV^{2}+2J_{-}\,dV\,dr+r^{2}d\Omega^{2},\qquad J_{-}(V,\infty)=1.
\]
 We take the spacetime to be flat for $V<0$ and exclude independent
incoming gravitational and scalar excitations. Let $\Theta$ denote
the unit step function and $\psi_{i0}$ the constants $\Phi_{0},\chi_{0}$
of Sec. III A. We impose asymptotic flatness at $\mathcal{I}^{-}$
by taking, at fixed $V\ne0$, 
\[
F=1-\frac{2M}{r}\Theta(V)+O(r^{-2}),\qquad J_{-}=1+O(r^{-2}),\qquad\psi_{i}=\psi_{i0}+O(r^{-2}).
\]
 With these falloffs both the scalar and the $J_{-}$ terms in the
incoming counterpart of \eqref{eq:charge} vanish. The incoming energy
is therefore $\mathcal{E}_{-}=\lim_{r\to\infty}m_{\mathrm{MS}}$.

We take the shell to consist of minimally coupled null dust. With
$\delta$ the Dirac delta function, the incoming energy and the stress
tensor of the shell satisfy 
\begin{equation}
\mathcal{E}_{-}(V)=M\Theta(V),\qquad4\pi r^{2}T^{{\rm shell}}_{VV}=M\delta(V).\label{eq:incoming}
\end{equation}
 The first condition fixes the energy at $\mathcal{I}^{-}$. The second
specifies the source all along the shell. The distinction matters
because the large radius expansion is nonuniform at $V=0$.

We label outgoing rays by $u$ and ingoing rays by $v$. With $e^{2\rho}$
the conformal factor of the radial metric we write 
\begin{equation}
ds^{2}=-e^{2\rho(u,v)}du\,dv+r^{2}(u,v)d\Omega^{2}.\label{eq:double}
\end{equation}
 The shell lies at $v=1$. Coordinate subscripts on the fields denote
partial derivatives, for example $r_{v}=\partial_{v}r$. We use $w=M(v-1)$
as an affine parameter on the initial outgoing ray $u=u_{i}=0$ and
impose $dw/dV=1$ at the shell alone. In these coordinates $4\pi r^{2}T^{{\rm shell}}_{vv}=M^{2}\delta(v-1)$,
whereas $d\mathcal{E}_{-}/dv=M\delta(v-1)$.

To obtain the jump conditions, recall that $\eta=R_{\gamma}+2=2+8r^{2}e^{-2\rho}(\rho-\log r)_{,uv}$
and write $D=a\Phi+8\pi f\chi$. Across a null hypersurface $\Sigma$
we define the jump of a quantity $Y$ by $[\![Y]\!]_{\Sigma}=Y_{+}-Y_{-}$,
where $Y_{+}$ and $Y_{-}$ are its limiting values to the future
and past of $\Sigma$, respectively. We omit the subscript when the
surface is clear. We take the fields and their first derivatives to
be continuous. We also set $[\![Y]\!]=[\![Y_{,w}]\!]=0$ for $Y=R_{4},\Box_{4}\Phi,\Box_{4}\chi$,
thereby excluding independent impulses in the trace and scalar equations.
With $\nabla^{(\gamma)}$ the covariant derivative of $\gamma_{AB}$,
the singular part of the $ww$ equation comes entirely from the last
term of \eqref{eq:reduced}, 
\begin{equation}
-\frac{4}{3}\left.\nabla^{(\gamma)}_{w}\nabla^{(\gamma)}_{w}(D\eta)\right|_{{\rm sing}}=2M\delta(w).\label{eq:etasource}
\end{equation}
 Let $\ell_{s}=1/\mu_{2}$ be the length scale of the additional spin-two
mode. Equating the coefficients of $\delta'(w)$ and $\delta(w)$
in turn, we find 
\begin{equation}
[\![\eta]\!]=0,\qquad[\![\eta_{,w}]\!]=\frac{6M}{\ell^{2}_{s}},\qquad\ell^{2}_{s}=\mu^{-2}_{2}=-4D_{0}=240.\label{eq:front}
\end{equation}
 Joining flat space directly to Schwarzschild would give $[\![\eta]\!]=12M/r$
and a term $-16D_{0}(M/r)\delta'(w)$ in the metric equation. This
double layer would be invisible in the energy at $\mathcal{I}^{-}$
since its coefficient vanishes as $r\to\infty$. A change of the outgoing
coordinate cannot remove the jump in the scalar $\eta$.

Let $q_{i}$ be the radius where the shell meets the initial outgoing
ray. We choose $u$ so that the radius on the shell is $r_{0}(u)=q_{i}-u/2$.
For $\mathbf{X}=(\Phi,\chi,r,\rho)$ we have at $v=1$ 
\begin{align}
\mathbf{X} & =(\Phi_{0},\chi_{0},r_{0},\tfrac{1}{2}\log M),\nonumber \\
\mathbf{X}_{,v} & =(0,0,M/2,0),\qquad\mathbf{X}_{,uv}=0.\label{eq:initial}
\end{align}
 In particular $F=-4e^{-2\rho}r_{u}r_{v}=1$ and $m_{\mathrm{MS}}=0$
on the front at every finite radius. The nonzero jump in \eqref{eq:front}
involves third derivatives of the metric. We impose it through the
data on the outgoing ray $u=0$.

The limits $r\to\infty$ and $V\downarrow0$ do not commute. To see
this in linearized theory, let $t_{f}$ be Minkowski time, $V=t_{f}+r$
and $U_{f}=t_{f}-r$. Write $H$ for $r$ times the $t_{f}t_{f}$
component of the linearized Ricci tensor. For $U_{f}<0$ the spin-two
equation \eqref{eq:flat} with the shell source gives 
\begin{equation}
(4\partial_{U_{f}}\partial_{V}+\ell^{-2}_{s})H=\frac{2M}{r\ell^{2}_{s}}\delta(V),\qquad H=rR^{(1)}_{t_{f}t_{f}},
\end{equation}
 where the superscript denotes first order in $M$. For $V>0$ put
$Z=\sqrt{-U_{f}V}/\ell_{s}$. Let $K_{\nu}$ denote the modified Bessel
function of the second kind of order $\nu$. The retarded solution
that decays at large $Z$ is $H=2MK_{0}(Z)/\ell^{2}_{s}$. Integrating
$\partial_{r}m^{(1)}_{\mathrm{MS}}=rH/2$ at fixed $t_{f}$ and using
the angular field equation gives 
\begin{equation}
m^{(1)}_{\mathrm{MS}}=M[1-ZK_{1}(Z)],\qquad\eta^{(1)}=\frac{12M}{r}\left[1-\frac{Z^{2}}{2}K_{2}(Z)\right].\label{eq:kernel}
\end{equation}
 The mass agrees with the single massive pole result of \citep{Frolov:2015shell}.
Since $Z^{2}=V(2r-V)/\ell^{2}_{s}$, at fixed $V>0$ the mass tends
to $M$ as $r\to\infty$, whereas at fixed $r$ it tends to zero as
$V\downarrow0$. The small $Z$ expansion of $\eta^{(1)}$ gives precisely
the slope in \eqref{eq:front}.

For the numerical evolution we replace $\mathcal{I}^{-}$ by the outgoing
ray $u=0$ meeting the shell at a large but finite radius $q_{i}$.
We choose the affine gauge $\rho=\tfrac{1}{2}\log M$ on this ray
and set 
\[
\psi_{i}=\psi_{i0},\qquad\psi_{i,u}=0,\qquad R_{4}=0.
\]
 These data approximate the incoming state. At finite radius the curvature
can source the auxiliary fields even in the absence of incident scalar
radiation. We use the linearized solution \eqref{eq:kernel} to prescribe
the Weyl curvature and solve the full nonlinear null constraint for
the metric. It is convenient to specify the Weyl mass $m_{W}=r\eta/12$,
which we relate to the angular component of the Weyl tensor in Sec.
VII G. On the initial ray we put $P=r_{u}$ and use a prime for $d/dw$.
The constraint and the definitions of $R_{4}$ and $\eta$ give 
\begin{align}
(r^{2}+2\ell^{2}_{s}m_{W}/r)r'' & =2\ell^{2}_{s}m_{W}''-rM\delta(w),\nonumber \\
P' & =-\frac{m_{W}}{2r^{2}},\qquad(\rho_{u})'=\frac{m_{W}/r-1/4-Pr'}{r^{2}}.\label{eq:inconstraint}
\end{align}
 At the corner $u=w=0$ we have $(r,r',P,\rho_{u})=(q_{i},1/2,-1/2,0)$.
Equation \eqref{eq:front} gives $m_{W}(0)=0$ and $m_{W}'(0^{+})=Mq_{i}/(2\ell^{2}_{s})$.
Thus $2\ell^{2}_{s}[\![m_{W}']\!]=q_{i}M$ and the two impulses in
\eqref{eq:inconstraint} cancel, leaving $r'$ continuous. The other
two equations give $P'=(\rho_{u})'=0$ at the corner, in agreement
with \eqref{eq:initial}.

To extend the weak field profile to finite $q_{i}$ we add a term
with adjustable amplitude $p_{s}$. For $w>0$ we take 
\begin{equation}
m_{W}=M\left[1-\frac{Z^{2}}{2}K_{2}(Z)+p_{s}Z^{4}e^{-Z}\right],\qquad Z=\sqrt{2q_{i}w}/\ell_{s}.\label{eq:profileinitial}
\end{equation}
 The scale $w\sim\ell^{2}_{s}/(2q_{i})$ describes the response of
the geometry to an infinitely thin shell. Since the term proportional
to $p_{s}$ vanishes quadratically in $w$ at the shock and exponentially
in $Z$ at large radius, it preserves both the junction conditions
at $w=0$ and the asymptotic condition $m_{W}\to M$. Once $m_{W}$
has settled to $M$, \eqref{eq:inconstraint} implies that $(m_{\mathrm{MS}}-M)/r$
is constant, since $m_{\mathrm{MS}}=r(1+4Pr')/2$ on this ray. We
adjust $p_{s}$ to set this constant to zero. This sets the energy
on the initial cut of future null infinity to $M$, independently
of the condition \eqref{eq:incoming} at past null infinity.

For the comparison of the three masses we take $q_{i}=20.99766247M$.
We test the dependence on $q_{i}$ at fixed $M=10$ in Sec. V C. For
$M=10$, 12 and 14, respectively, the values of $10^{5}p_{s}$ are
$-3.1251$, $-2.2141$ and $-1.6473$.

The retarded time $U$ labels outgoing rays and the advanced time
$T$ labels ingoing rays. Let $q=r(0,v)$ be the radius where an ingoing
ray meets the initial outgoing ray. The condition $dw/dV=1$ fixes
the scale of $w$ at the shell. We choose $T$ to vanish there and
require $dq/dT\to1/2$ at large radius along the initial outgoing
ray, as in flat space. This gives 
\begin{equation}
T=2Aw,\qquad A=\lim_{w\to\infty}\frac{dq}{dw}.\label{eq:clock}
\end{equation}
 In the Schwarzschild exterior of a classical null shell, $dq/dV=(1-2M/q)/2$
and $q$ is linear in the affine parameter $w$. Thus $dq/dw$ jumps
at the shell from $1/2$ to $A_{{\rm cl}}=(1-2M/q_{i})/2$ and remains
constant thereafter. In the fourth-order theory $dq/dw$ is continuous
at the shell and evolves from $1/2$ to $A$ according to \eqref{eq:inconstraint}.
For $M=10$, 12 and 14 we find $A=0.452856$, $0.452712$ and $0.452624$,
respectively. All three values agree to within $0.11$ percent with
$A_{{\rm cl}}\simeq0.452376$ for our common choice of $q_{i}/M$.

We solve the four coupled equations for $\partial^{2}_{u}\partial^{2}_{v}\mathbf{X}$
by three-stage Gauss collocation in each null direction. Each cell
carries the fields, their first derivatives and their mixed derivatives.
A graded mesh in $w$ resolves the integrable logarithm in $m_{W}''$
at the front. Near the apparent horizon the adaptive increments in
$u$ can be much smaller than the spacing between consecutive floating
point values of $u$. We keep these increments separately and rescale
derivatives by the cell widths. We can thus resolve the slope of the
apparent horizon even at late times.

To follow the radiation to future null infinity we use two grids.
On each outgoing ray we integrate from $v=1$ to a chosen value $v_{b}$
on the inner grid and continue to infinity on the outer grid. The
common boundary is the ingoing null ray $v=v_{b}$. We test the dependence
of the results on $v_{b}$ in Sec. V C.

On the outer grid the label $q_{b}=r(u_{i},v_{b})$ of the matching
surface is constant, while its radius $r(u,v_{b})$ decreases as $u$
increases. We take this decrease as our time coordinate $t$. We denote
the compact radial coordinate by $X_{c}$ and the metric coefficient
in the new null coordinates by $G$, 
\begin{equation}
t=q_{b}-r(u,v_{b}),\qquad X_{c}=1-q_{b}/q,\qquad ds^{2}=-2G(t,q)dt\,dq+r^{2}d\Omega^{2}.
\end{equation}
 The matching surface lies at $X_{c}=0$, where the inner solution
supplies the fields and their derivatives transformed to the new coordinates.
We evolve $\Phi,\chi,r-q$ and $\tfrac{1}{2}\log G$ by implicit second-order
differencing with a variable step in $t$. At future null infinity,
$X_{c}=1$, we use the limiting metric equations and the two scalar
transport equations \eqref{eq:Q}. These equations determine $F_{\infty}$
as part of the evolution.

Let $G_{\infty}=\lim_{q\to\infty}G(t,q)$. We fix the origin of Bondi
time $U$ on the initial outgoing ray. We obtain the conversion to
$U$ and the coefficients in \eqref{eq:asymptotic} from 
\begin{align}
dU & =G_{\infty}dt,\qquad\frac{dU}{du}=\lim_{v\to\infty}\frac{e^{2\rho}}{2r_{v}},\qquad U(u_{i})=0,\nonumber \\
F_{\infty} & =-\frac{2r_{t}}{G_{\infty}},\qquad B=-\frac{q_{b}r_{tX_{c}}}{G_{\infty}}+\frac{F_{\infty}j}{2},\qquad s_{i}=-q_{b}\psi_{i,X_{c}}.\label{eq:extract}
\end{align}
 We evaluate the second line at $X_{c}=1$. In expressions for the
radiation at infinity a prime again denotes $d/dU$. We can now compute
the remaining energy either directly on each cut from \eqref{eq:charge}
or by integrating the luminosity \eqref{eq:lum}. We denote the latter
estimate by $m$, 
\begin{equation}
m(U)=M-\int^{U}_{0}\mathcal{L}(\widetilde{U})\,d\widetilde{U}.\label{eq:balance}
\end{equation}
 We use $m$ in the luminosity plots because the integral is less
sensitive to numerical errors. Its first zero defines the Bondi time
$U_{0}$ at which the net radiated energy equals $M$. We thus determine
$U_{0}$ without assuming a mass loss law.

\subsection{Luminosity at future null infinity}

For a Schwarzschild black hole of fixed mass $m>0$, let $\mathcal{L}_{\mathrm{H}}(m)$
denote the stationary Hawking luminosity and $A_{\mathrm{H}}$ its
mass-independent coefficient. Integrating the flux in Eq. (24) of
\citep{Liu:2025xfu} over a large sphere gives 
\begin{equation}
\mathcal{L}_{\mathrm{H}}(m)=\frac{A_{\mathrm{H}}}{m^{2}},\qquad A_{\mathrm{H}}=4\pi\left(2f^{2}+\frac{(a+b)^{2}}{32\pi^{2}b}\right)=\frac{1}{48\pi}\label{eq:hawking}
\end{equation}
 for the couplings \eqref{eq:parameters}. Using the same effective
action in the stationary and dynamical calculations allows us to isolate
departures from the adiabatic law.

We can compare the two luminosities either at equal remaining energy
or at equal Bondi time. At equal remaining energy $m>0$ the ratio
is $48\pi m(U)^{2}\mathcal{L}(U)$, with $m$ given by \eqref{eq:balance}.
At equal Bondi time we need the mass $m_{\mathrm{ad}}(U)$ of a black
hole which has radiated at the adiabatic rate since $U=0$. Integrating
$dm_{\mathrm{ad}}/dU=-\mathcal{L}_{\mathrm{H}}(m_{\mathrm{ad}})$
with $m_{\mathrm{ad}}(0)=M$ gives the mass and the adiabatic lifetime
$\tau_{\mathrm{ad}}$ 
\begin{equation}
m_{\mathrm{ad}}(U)=\left(M^{3}-\frac{U}{16\pi}\right)^{1/3},\qquad\tau_{\mathrm{ad}}=16\pi M^{3}.\label{eq:lifetime}
\end{equation}
 Both evolutions start at $U=0$, so the comparison at equal time
includes the initial transient.

\begin{figure}[htbp]
\centering
\begin{centering}
\includegraphics[width=1\linewidth]{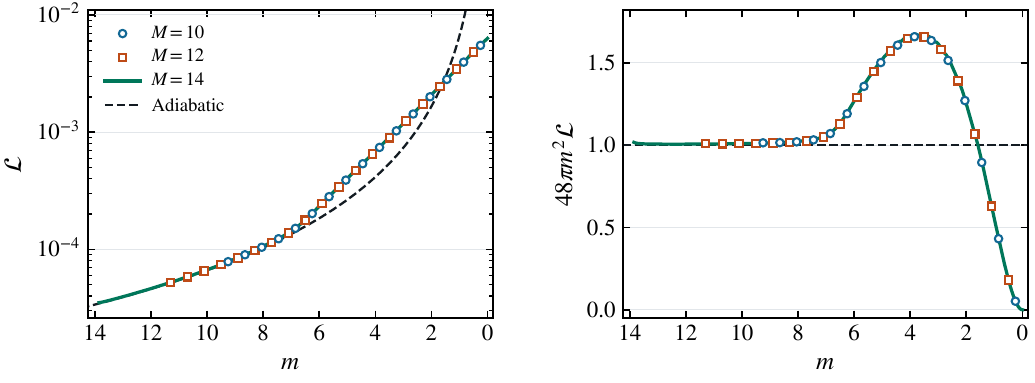}
\par\end{centering}
\caption{Luminosity at equal remaining energy $m$ for $350M\protect\leq U\protect\leq U_{0}$.
Time increases from left to right. The circles and squares give samples
of the $M=10$ and 12 evolutions. The solid curve gives the $M=14$
result. The dashed curves show the adiabatic prediction \eqref{eq:hawking}
on the left and unit ratio on the right. The ratio vanishes at $m=0$
because of the factor $m^{2}$, while the luminosity remains finite.\label{fig:flux}}
\end{figure}

During the initial transient, $0\leq U\leq350M$, the ratio at equal
energy peaks at 1.08, 1.23 and 1.36 for $M=10$, 12 and 14, respectively.
At $U=U_{0}/2$ the excess over the adiabatic value is only 1.9, 1.0
and 0.7 percent. As the mass decreases further the excess grows to
about 6 percent at $m=7$, 26 percent at $m=6$ and 51 to 52 percent
at $m=5$. It reaches about 67 percent near $m=3.7$ (Fig. \ref{fig:flux}).

We use $m=7$ as a reference point since the excess has become appreciable
by then. Over $1\leq m\leq7$ the largest of the three luminosities
at any given $m$ exceeds the smallest by at most 1.2 percent. The
times from $m=7$ to $m=0$ are approximately 13251, 13238 and 13175
for $M=10$, 12 and 14, respectively.

\begin{table}[htbp]
\centering
\begin{centering}
\begin{tabular}{rrrrrr}
\toprule 
$M$ & $U_{0}$ & $U_{0}/\tau_{\mathrm{ad}}$ & $\mathcal{L}(U_{0})$ & $m_{\mathrm{ad}}(U_{0})$ & $\mathcal{L}(U_{0})/\mathcal{L}_{\mathrm{H}}(m_{\mathrm{ad}}(U_{0}))$\tabularnewline
\midrule
10 & 46322 & 0.922 & 0.006286 & 4.28 & 17.4\tabularnewline
12 & 82553 & 0.950 & 0.006295 & 4.41 & 18.4\tabularnewline
14 & 133288 & 0.966 & 0.006317 & 4.52 & 19.5\tabularnewline
\bottomrule
\end{tabular}
\par\end{centering}
\caption{Bondi time $U_{0}$ at which the integrated luminosity first equals
$M$. The last two columns give the adiabatic mass at $U_{0}$ and
the ratio of the numerical and adiabatic luminosities at that time.\label{tab:zeros}}
\end{table}

For $0<m\lesssim1.6$ the luminosity continues to rise but falls below
$A_{\mathrm{H}}/m^{2}$. At equal Bondi time the ordering is reversed.
At $U_{0}$ the adiabatic mass is still greater than 4 and the numerical
luminosity is 17 to 20 times the adiabatic value (Table \ref{tab:zeros}).
Near the first zero we find 
\begin{equation}
m(U)=-\mathcal{L}(U_{0})(U-U_{0})+O((U-U_{0})^{2}),\qquad\mathcal{L}(U_{0})\simeq0.0063.\label{eq:zero}
\end{equation}
 The remaining energy passes through zero after 92 to 97 percent of
the adiabatic lifetime. In all three solutions the luminosity is still
finite and positive at the crossing.

\subsection{Numerical checks}

We first check the dependence of $U_{0}$ on the discretization. Table
\ref{tab:checks} gives the parameters used for Fig. \ref{fig:flux}.
The inner and outer grids meet on the ingoing null ray $w=w_{b}=M(v_{b}-1)$.
We denote the cell width in $w$ away from the shell on the inner
grid by $\Delta w$ and the number of equal intervals on $0\leq X_{c}\leq1$
by $N_{X_{c}}$.

Keeping the data on the common boundary fixed, we reduce $N_{X_{c}}$
from 512 to 256 and increase the maximum step in $t$ from 1.1 to
1.8. We also raise the step control parameter from 0.005 to 0.008.
This parameter limits the predicted changes per step in $\log G_{\infty}$,
$\log F_{\infty}$, $0.04z_{\Phi}$ and $0.1z_{\chi}$. The shift
in $U_{0}$ is less than 0.02 units of Bondi time in all three cases.
At the coarser outer resolution we then move the boundary inward,
reducing $w_{b}$ by 2560 for $M=10$ and by 5120 for $M=12$ and
14. The additional change in $U_{0}$ is at most about 0.04.

We repeat the inner evolution with $\Delta w=8.75$ in place of 10,
changing the steps near the shell, the location of the common boundary
and the iteration procedure. With 256 outer intervals the two inner
grids give values of $U_{0}$ differing by 1.2, 8.2 and 22.7 units
of Bondi time for $M=10$, 12 and 14, respectively. These differences
are less than 0.02 percent of $U_{0}$.

The energy constraint requires $m(U)=\mathcal{E}(U)$ on each cut.
As an internal check we compare the energy obtained by integrating
the luminosity with the charge evaluated directly from the same fields
using \eqref{eq:charge}. Let $U_{\mathcal{E}}$ denote the first
zero of the direct charge. To measure the effect of the difference
on the luminosity comparison we define the ratio $R_{E}$ for either
estimate $E=m$ or $E=\mathcal{E}$ by 
\[
R_{E}(U)=\frac{\mathcal{L}(U)}{\mathcal{L}_{\mathrm{H}}(E(U))}=48\pi E(U)^{2}\mathcal{L}(U),\qquad E(U)>0.
\]

\begin{table}[htbp]
\centering
\begin{centering}
\begin{tabular}{lrrr}
\toprule 
 & $M=10$ & $M=12$ & $M=14$\tabularnewline
\midrule
Common boundary $w_{b}$ & 56886.76 & 100406.76 & 159286.76\tabularnewline
Inner grid spacing $\Delta w$ & 10 & 10 & 10\tabularnewline
Outer intervals $N_{X_{c}}$ & 512 & 512 & 512\tabularnewline
\midrule
First zero of $m$, $U_{0}$ & 46322.05 & 82552.75 & 133287.58\tabularnewline
First zero of $\mathcal{E}$, $U_{\mathcal{E}}$ & 46334.16 & 82563.54 & 133296.98\tabularnewline
Maximum of $|\mathcal{E}-m|$ & 0.077 & 0.068 & 0.060\tabularnewline
Maximum of $R_{m}$ & 1.660 & 1.663 & 1.675\tabularnewline
Maximum of $R_{\mathcal{E}}$ & 1.694 & 1.694 & 1.708\tabularnewline
\bottomrule
\end{tabular}
\par\end{centering}
\caption{Grid parameters and energy balance. We interpolate linearly between
successive cuts to locate the zeros in Bondi time. The maxima in the
last three rows are taken over $0\protect\leq U\protect\leq U_{0}$,
with $R_{m}(U_{0})$ defined by continuity. Extra digits in the times
distinguish the two estimates of the zero on each grid.\label{tab:checks}}
\end{table}

The direct charge depends on subleading radial derivatives of the
fields. Its first zero occurs 12.1, 10.8 and 9.4 units of Bondi time
later than $U_{0}$ for $M=10$, 12 and 14, respectively. Using $\mathcal{E}$
to evaluate the adiabatic luminosity increases the peak ratio by about
2 percent. With either estimate the peak excess over the adiabatic
prediction is greater than 65 percent in all three runs.

The dominant contribution to the excess luminosity comes from the
leading scalar term in \eqref{eq:lum}. With primes denoting $d/dU$
we find for all three masses 
\[
\frac{\left|\mathcal{L}-\sum_{i}\Lambda_{i}p^{2}_{i}\right|}{|\mathcal{L}|}=\frac{\left|\tfrac{3}{4}(j')^{2}+2\sum_{i}\Lambda_{i}p_{i}'s_{i}'\right|}{|\mathcal{L}|}<0.0025,\qquad350M\leq U\leq U_{0}.
\]
 Thus the leading scalar term alone reproduces the luminosity to within
0.25 percent after the initial transient and through the first zero,
including the peak in the ratio near $m=3.7$.

We next test the approximation to the data at $\mathcal{I}^{-}$ by
moving the initial outgoing ray farther out. For $M=10$ we repeat
the evolution with $q_{i}=50M$ and $100M$, each at two inner grid
spacings. When reducing $\Delta w$ from 9 to 8 we also reduce the
maximum step near the shell from 0.5 to 0.375 in $w$ and the maximum
step in $u$ from 1.5 to 1.1. We keep the source \eqref{eq:incoming}
and the scalar data fixed. Adjusting the profile \eqref{eq:profileinitial}
as in Sec. V A gives $p_{s}=-2.458\times10^{-6}$ and $-3.292\times10^{-7}$,
respectively.

Both the normalization of $T$ and the origin of $U$ depend on the
choice of initial ray. To compare the runs we use the outgoing ray
which meets the shell at $q_{{\rm ref}}=20.99766247M$. Its coordinate
is $u_{{\rm ref}}=2(q_{i}-q_{{\rm ref}})$. We label each ingoing
ray by twice the increase in areal radius along this reference ray
and set the Bondi clock to zero where the reference ray reaches $\mathcal{I}^{+}$,
\[
T_{{\rm ref}}(v)=2[r(u_{{\rm ref}},v)-q_{{\rm ref}}],\qquad\widehat{U}=U-U(u_{{\rm ref}}).
\]
 We report the first zero as $\widehat{U}_{0}=U_{0}-U(u_{{\rm ref}})$,
retaining the original lower limit in \eqref{eq:balance}.

On each ingoing ray let $u_{H}$ and $r_{H}$ denote the outgoing
coordinate and radius of the apparent horizon, the outermost marginally
trapped sphere with $r_{v}=0$ and $r_{u}<0$. To average over small
oscillations near the turnaround we fit a quadratic to $r_{H}$ in
the common interval $|T_{{\rm ref}}-35540|\leq1000$. We denote its
vertex by $(T_{{\rm ref},m},r_{m,{\rm ref}})$ and the subsequent
interval in $T_{{\rm ref}}$ until $r_{H}=1000$ by $\Delta T_{1000}$.
We use $r_{m,{\rm ref}}$ in Table \ref{tab:radius} to distinguish
this estimate from $r_{m}$ in Appendix \ref{app:minimum}, where
the fit interval is specified in $w$.

\begin{table}[htbp]
\centering
\begin{centering}
\begin{tabular}{rrrrrr}
\toprule 
$q_{i}/M$ & $\Delta w$ & $\widehat{U}_{0}$ & $T_{{\rm ref},m}$ & $r_{m,{\rm ref}}$ & $\Delta T_{1000}$\tabularnewline
\midrule
20.998 & 10 & 46322.05 & 35539.73 & 14.11957 & 14686.76\tabularnewline
50 & 9 & 46321.68 & 35539.72 & 14.11956 & 14686.44\tabularnewline
100 & 9 & 46321.63 & 35539.55 & 14.11956 & 14686.55\tabularnewline
50 & 8 & 46321.43 & 35539.30 & 14.11956 & 14686.62\tabularnewline
100 & 8 & 46321.41 & 35539.30 & 14.11956 & 14686.60\tabularnewline
\bottomrule
\end{tabular}
\par\end{centering}
\caption{Dependence on the initial radius for $M=10$ and $N_{X_{c}}=512$.
The first row uses the evolution of Table \ref{tab:checks} and the
apparent horizon shown in Fig. \ref{fig:horizon}. Extra digits indicate
the small changes between runs.\label{tab:radius}}
\end{table}

The apparent horizon turns around at $r_{m,{\rm ref}}\simeq14.12$
in all five runs (Table \ref{tab:radius}). For $\Delta w=8$ the
times of the minimum measured in $T$ differ by $27.44$ between $50M$
and $100M$. Measured in $T_{{\rm ref}}$ they agree to within $0.002$.
The fitted radii differ by less than $10^{-6}$. For comparison, increasing
the half-width of the fit from 500 to 1500 shifts the minimum by about
$4.3$ in $T_{{\rm ref}}$ and $0.00043$ in radius. The change in
$\widehat{U}_{0}$ on doubling $q_{i}$ is $0.016$, well below the
differences $U_{\mathcal{E}}-U_{0}$ of $9.06$ and $7.55$ in the
two runs.

In all four additional runs $u_{H}$ decreases as $r_{H}$ increases
from 50 to beyond 1850. The expanding apparent horizon is spacelike
throughout this interval. Over the common range $500\leq r_{H}\leq1500$
the fit of Sec. VII C gives $|du_{H}/dr_{H}|\propto r^{-p}_{H}$ with
$p=6.019$ to three decimal places in every run.

We use the two runs with $\Delta w=8$ to check the late time behavior
at $\mathcal{I}^{+}$. We divide the Bondi time for $F_{\infty}$
to double from $2^{17}$ to $2^{18}$ by the time for the preceding
doubling. With 512 outer intervals the ratios are $0.70486$ and $0.70487$
for $q_{i}=50M$ and $100M$, respectively. We then use 768 intervals,
a maximum step in $t$ of 0.85 and a step control parameter of 0.0035.
Both ratios become $0.70826$, close to the value $1/\sqrt{2}$ predicted
by the inverse square law of Sec. VII E.

At the radial maximum of $F$ on each cut we measure the angular tidal
curvature $\mathcal{T}$ in the parallel transported frame of Sec.
VII F. To compare the runs at equal $F_{\infty}$ we interpolate $\log r$
and $\log\mathcal{T}$ in $\log F_{\infty}$. With 768 intervals the
tide grows from $16.7$ at $r\simeq2.88\times10^{4}$ to about $3871$
at $r\simeq4.95\times10^{5}$ as $F_{\infty}$ increases from $2^{10}$
to $2^{18}$. At the latter level doubling $q_{i}$ changes the tide
from $3870.7$ to $3870.8$. With 512 intervals the corresponding
values are $3860.3$ and $3860.5$.

We can check the magnitude of the tide using only first derivatives
of the metric. In each calculation with 768 intervals we follow the
ingoing ray with $q=630200$ from the first cut reaching $F_{\infty}=2^{16}$
to the first reaching $2^{18}$. The label $q$ is defined on the
initial ray of each run, so this comparison samples slightly different
geodesics. The radius decreases at all five sampled points on each
segment. Equation \eqref{eq:tidalbound} then gives lower bounds of
about $2106$ and $2107$ on the maximum tide along the two segments.

At the maximum of $F$ the tide is more sensitive to the outer grid
spacing than to the initial radius. Moving the initial ray closer
to $\mathcal{I}^{-}$ by doubling $q_{i}$ from $50M$ to $100M$
leaves both the reversal of the apparent horizon and the growth of
tidal forces on successively later rays essentially unchanged for
$M=10$.

\section{A thunderpop of finite duration}

In the model of Russo, Susskind and Thorlacius \citep{Russo:1992ax}
the thunderpop is an outgoing shock. Here we consider a thunderpop
in which the transition to a flat exterior takes place over a finite
interval of retarded time beginning at the first zero $U_{\mathcal{E}}$
of the charge \eqref{eq:charge}. The two times $U_{\mathcal{E}}$
and $U_{0}$ coincide in the continuum by energy conservation. On
the grid we use the direct charge since the junction conditions involve
the fields on the cut. We obtain the radial profiles on this cut by
cubic interpolation through the four neighboring slices. The resulting
times agree with the linear interpolation in Table \ref{tab:checks}
to the precision shown.

\subsection{Matching conditions for the auxiliary fields}

On all three cuts $F_{\infty}-1$ is about $4.4\times10^{-5}$. The
main obstacle to joining to a flat vacuum is that both auxiliary fields
still vary with radius. We can quantify this obstruction using the
next order in the expansion at infinity.

Define the signed Weyl coefficient $M_{C}$ by $\eta=12M_{C}/r+\cdots$.
Throughout the transition we retain \eqref{eq:linear} and the subleading
falloff of the original exterior, 
\begin{equation}
J=1+\frac{j}{r}+\frac{3j^{2}}{4r^{2}}+\cdots,\qquad M_{C}=B-\frac{1}{2}F_{\infty}j.
\end{equation}
 Let $\delta_{i\Phi}$ be one for $i=\Phi$ and zero for $i=\chi$.
For the parameters \eqref{eq:parameters} it is convenient to combine
the coefficient $y_{i}$ of $r^{-2}$ with lower order terms into
$Q_{i}$. Its definition and transport equation are 
\begin{equation}
Q_{i}=y_{i}-\frac{js_{i}}{2}+\delta_{i\Phi}\frac{j^{2}}{16\pi},\qquad Q_{i}''=-\frac{1}{2}M_{C}p_{i}.\label{eq:Q}
\end{equation}
 To obtain these equations we expand \eqref{eq:fields} through order
$q^{-4}$ in double null coordinates. Write $r=q+B_{0}(U)+B_{1}(U)/q+\cdots$
and denote the coefficient of $q^{-2}$ in $\psi_{i}$ by $\psi_{i,2}$.
Then $B_{0}'=(j'-1)/2$, $B_{1}'=M_{C}$ and $y_{i}=\psi_{i,2}+B_{0}s_{i}$.

For a direct junction consider the $\chi$ equation alone. We label
ingoing null rays during the transition by $X_{{\rm tr}}=1/[q+B_{0}(U_{\mathcal{E}})]$,
which increases inwards from zero at infinity. We write the radial
conformal metric as $\gamma_{AB}dy^{A}dy^{B}=2e^{2\omega}dU\,dX_{{\rm tr}}$,
with $\omega=\omega(U,X_{{\rm tr}})$. The inherited solution lies
to the past and the proposed vacuum to the future of $U=U_{\mathcal{E}}$.
For a continuous metric with bounded $\eta$, a jump $[\![\chi]\!]$
across the ray gives a derivative of a delta function in the fourth-order
equation unless $\partial_{X_{{\rm tr}}}(e^{-2\omega}[\![\chi_{,X_{{\rm tr}}}]\!])=0$.
Indeed the highest derivative term in the reduced equation is $4\partial_{U}\partial_{X_{{\rm tr}}}(e^{-2\omega}\chi_{,UX_{{\rm tr}}})$.
On the inherited side $e^{-2\omega}\chi_{,X_{{\rm tr}}}=s_{\chi}+2Q_{\chi}X_{{\rm tr}}+\cdots$,
whereas on the constant-field side it vanishes. Since $Q_{\chi}\ne0$
in all three solutions, an ordinary matter shell coupled only to the
metric cannot implement this junction.

Now let $\xi=U-U_{\mathcal{E}}$ and allow a transition of duration
$W$. We use $\xi$ as the argument of the fields and their derivatives,
so that $\xi=0$ denotes the inherited cut. If the transition ends
in Minkowski space with constant fields, $Q_{i}(W)=Q_{i}'(W)=0$.
Integrating \eqref{eq:Q} gives two moments for each field, 
\begin{equation}
\int^{W}_{0}M_{C}p_{i}\,d\xi=2Q_{i}'(0),\qquad\int^{W}_{0}\xi M_{C}p_{i}\,d\xi=-2Q_{i}(0).\label{eq:moments}
\end{equation}
 Taking the moment about $W/2$ and using $\int^{W}_{0}|\xi-W/2|\,d\xi=W^{2}/4$
gives the following lower bound $b_{i}$ on the peak magnitude of
$M_{C}p_{i}$, 
\begin{equation}
\max_{0\leq\xi\leq W}|M_{C}p_{i}|\ \geq b_{i}=\frac{4}{W^{2}}\left|2Q_{i}(0)+WQ_{i}'(0)\right|.\label{eq:bound}
\end{equation}

\begin{table}[htbp]
\centering
\begin{centering}
\begin{tabular}{rrrrrrr}
\toprule 
$M$ & $10^{-6}Q_{\Phi}$ & $10^{-6}Q_{\chi}$ & $Q_{\Phi}'$ & $Q_{\chi}'$ & $b_{\Phi}$ & $b_{\chi}$\tabularnewline
\midrule
10 & 42.40 & $-14.98$ & 1933 & $-680$ & 1372 & 485\tabularnewline
12 & 134.80 & $-47.65$ & 3378 & $-1191$ & 4341 & 1534\tabularnewline
14 & 351.54 & $-124.28$ & 5394 & $-1904$ & 11292 & 3992\tabularnewline
\bottomrule
\end{tabular}
\par\end{centering}
\caption{Values of $Q_{i}$ and $Q_{i}'$ at the first zero of the charge and
lower bounds $b_{i}$ on the maximum of $|M_{C}p_{i}|$ during a transition
of duration $W=500$.\label{tab:moments}}
\end{table}

The bounds apply to a transition to a constant-field vacuum with no
additional sources in the scalar equations. For $W=500$ the lower
bounds in Table \ref{tab:moments} already greatly exceed the initial
magnitudes of $M_{C}p_{\Phi}$ and $M_{C}p_{\chi}$, which range from
$0.020$ to $0.054$ and from $0.0064$ to $0.018$, respectively.
Moreover, \eqref{eq:moments} implies $\int^{W}_{0}|M_{C}p_{i}|\,d\xi\geq2|Q_{i}(0)|/W$.
This integral diverges as $W\to0$. Even at zero energy an ordinary
null shell cannot join the solution to flat spacetime with constant
auxiliary fields.

\subsection{A finite transition with additional matter}

For a transition of finite duration we retain the two scalar equations,
solve for a geometry satisfying the boundary conditions and infer
the additional stress tensor $T^{\mathrm{add}}_{ab}$ from the Einstein
equation, 
\begin{equation}
T^{\mathrm{add}}_{ab}=\frac{1}{8\pi}G_{ab}-\langle T_{ab}\rangle.
\end{equation}
 The scalar equations ensure conservation of this tensor. We can test
the null energy condition by evaluating its contraction with a null
vector.

At infinity we choose smooth pulses in $p_{i}$ which turn off before
$\xi=W$. We add 16 polynomial modes to each $s_{i}$, tapered at
both ends. With zero additional matter luminosity at infinity, we
integrate \eqref{eq:lum} to obtain $\mathcal{E}$ and solve \eqref{eq:charge}
for $B$, and hence for $M_{C}$. For fixed $p_{i}$ this makes the
four conditions \eqref{eq:moments} and the condition $\mathcal{E}(W)=0$
linear in the mode amplitudes.

To continue inwards define the radial integral $w_{c}$, the shifted
fields $Z_{i}$ and their rescaled mixed derivatives $V_{i}$ by 
\begin{align}
w_{c} & =\int^{X_{{\rm tr}}}_{0}e^{2\omega(U,\widetilde{X}_{{\rm tr}})}d\widetilde{X}_{{\rm tr}},\qquad\eta=2-4e^{-2\omega}\omega_{,UX_{{\rm tr}}},\nonumber \\
Z_{i} & =\psi_{i}-\frac{\delta_{i\Phi}}{2\pi}\log(rX_{{\rm tr}}),\qquad V_{i}=2e^{-2\omega}Z_{i,UX_{{\rm tr}}}.\label{eq:shiftedfields}
\end{align}
 The subtraction in $Z_{\Phi}$ isolates the dependence on the physical
radius $r$. With $D_{\Phi},D_{\chi}$ denoting the source functions
given in the last line, \eqref{eq:fields} becomes 
\begin{align}
 & 2V_{i,UX_{{\rm tr}}}+\tfrac{1}{3}\left\{ \partial_{U}[(\eta-6)Z_{i,X_{{\rm tr}}}]+\partial_{X_{{\rm tr}}}[(\eta-6)Z_{i,U}]\right\} \nonumber \\
 & \hspace{12mm}=e^{2\omega}D_{i}-\frac{\delta_{i\Phi}}{6\pi}\left(\eta_{,UX_{{\rm tr}}}+\frac{\eta_{,U}}{X_{{\rm tr}}}\right),\nonumber \\
 & D_{\Phi}=-\frac{\eta^{2}}{8\pi}+\frac{\eta-2}{2\pi},\qquad D_{\chi}=\frac{f\eta^{2}}{3}.\label{eq:auxmatch}
\end{align}
 At fixed $X_{{\rm tr}}$ the derivative transverse to either junction
is $\partial_{U}$. At $\xi=0$ we take the radial profiles of $\omega$,
$\eta$, $Z_{i}$ and $V_{i}$ from the inherited solution. Integrating
$Z_{i,UX_{{\rm tr}}}=e^{2\omega}V_{i}/2$ inwards from $Z_{i,U}=p_{i}$
at infinity then fixes $Z_{i,U}$ on this cut. We write $r=1/w_{c}+j/2+\delta r$
and match $r$ to its inherited value. For $\delta r$ we use a cubic
in $\xi$ with derivatives estimated from the four neighboring slices
and taper it smoothly to zero.

We use implicit midpoint steps in $X_{{\rm tr}}$ and Simpson quadrature
in $U$. At each radial step we vary four coefficients in a time-dependent
ansatz for $\eta$ to impose $(V_{\Phi},V_{\chi})=(1/(2\pi),0)$ and
$(Z_{\Phi,X_{{\rm tr}}},Z_{\chi,X_{{\rm tr}}})=(\partial_{X_{{\rm tr}}}\log(w_{c}/X_{{\rm tr}})/(2\pi),0)$
at $\xi=W$. On this cut $\eta=j=\delta r=0$, $w_{c,U}=w^{2}_{c}/2$
and $p_{i}=0$. It follows that $Z_{\Phi,U}=w_{c}/(4\pi)$ and $Z_{\chi,U}=0$.
Since $r=1/w_{c}$, the logarithm in \eqref{eq:shiftedfields} cancels
the contribution of $Z_{\Phi,U}$ to $\Phi_{,U}$. Thus both the radial
and transverse derivatives of each auxiliary field vanish at the junction
to flat space.

We take $W=500$ and restrict the calculation to $q\geq q_{b}$. For
$M=10,12,14$ the inner boundary moves from $r=2833,4461,5787$ to
$r=2584,4212,5537$, respectively. Doubling the number of intervals
in $X_{{\rm tr}}$ and $U$ from $240\times480$ to $480\times960$
reduces the largest final $|F-1|$ over the three grids from $7.0\times10^{-8}$
to $9.6\times10^{-9}$. The largest final difference between either
scalar and its value at infinity decreases from $7.7\times10^{-5}$
to $5.4\times10^{-5}$. As a separate check we isolate $V_{i,UX_{{\rm tr}}}$
on the left of \eqref{eq:auxmatch} and evaluate derivatives by cubic
splines. On the finer grids the root mean square residual divided
by the root mean square of the corresponding right hand side is below
$6\times10^{-7}$ for each field, omitting the two rows of points
nearest each edge.

Continuity of the radial profiles of $Z_{i}$, $V_{i}$ and $\eta$
at each junction excludes distributional sources in the scalar equations
\eqref{eq:auxmatch}. The metric equations also contain second derivatives
of curvature. For example, a jump in $\partial_{U}(D\eta)$ would
give an impulse in the $UU$ constraint, as in \eqref{eq:etasource}.
The interior residuals alone cannot exclude a surface contribution
to $T^{{\rm add}}_{ab}$ at either junction.

For $M=10$, 12 and 14 the integrals of $\max(\mathcal{L},0)$ over
the transition are about $1032,3089,6828$, respectively. The negative
contributions cancel them by construction. The large positive and
negative contributions depend on the profiles. The bound \eqref{eq:bound}
applies to $M_{C}p_{i}$ and gives no comparable lower bound on the
radiated energy.

Testing the averaged null energy condition requires a complete geodesic.
For a local test take the ingoing ray halfway across the grid in $X_{{\rm tr}}$
with tangent $k_{{\rm add}}=\partial_{U}$ at fixed $X_{{\rm tr}}$.
In all three examples $T^{\mathrm{add}}_{ab}k^{a}_{{\rm add}}k^{b}_{{\rm add}}$
takes both signs along this segment.

The nature of the source and its continuation inwards to the collapsing
shell remain open. Our results support a thunderpop of finite duration
in the large radius exterior, with additional matter that violates
the null energy condition.

\section{Continuing the semiclassical solution}

We now follow the solution beyond the first zero of the energy without
adding matter.

\subsection{The sign of the remaining energy}

We first evaluate the finite surface correction $C_{\partial}(U)$
to the energy defined in Sec. IV C, taking $\alpha_{\partial}=1$.
Since the total energy passes through zero, we compare $|C_{\partial}|$
on each cut with the largest absolute value of the four terms in \eqref{eq:charge},
counting the scalar sum as one term. Up to $U_{0}$ we find $|C_{\partial}|<0.004$
and a ratio below 0.6 percent in all three evolutions.

Since $C_{\partial}(0)=0$, integrating $\mathcal{L}-C_{\partial}'$
gives $m+C_{\partial}$ for the remaining energy. Its first zero occurs
0.16, 0.16 and 0.18 units of Bondi time before $U_{0}$ for $M=10$,
12 and 14, respectively. These shifts are smaller than the changes
due to the choice of inner grid in Sec. V C.

The surface term changes the luminosity by $-C_{\partial}'$. For
$\alpha_{\partial}=1$ we differentiate a cubic spline through the
values of $C_{\partial}$ on successive cuts. We find $|C_{\partial}'|/\mathcal{L}<0.0072$
for $350M\leq U\leq U_{0}$ in all three evolutions. Replacing $m$
and $\mathcal{L}$ by $m+C_{\partial}$ and $\mathcal{L}-C_{\partial}'$
changes the peak value of $48\pi m^{2}\mathcal{L}$ in Fig. \ref{fig:flux}
by less than $0.13\%$. The excess luminosity is therefore insensitive
to this choice of surface term.

\begin{figure}[htbp]
\centering
\begin{centering}
\includegraphics[width=1\linewidth]{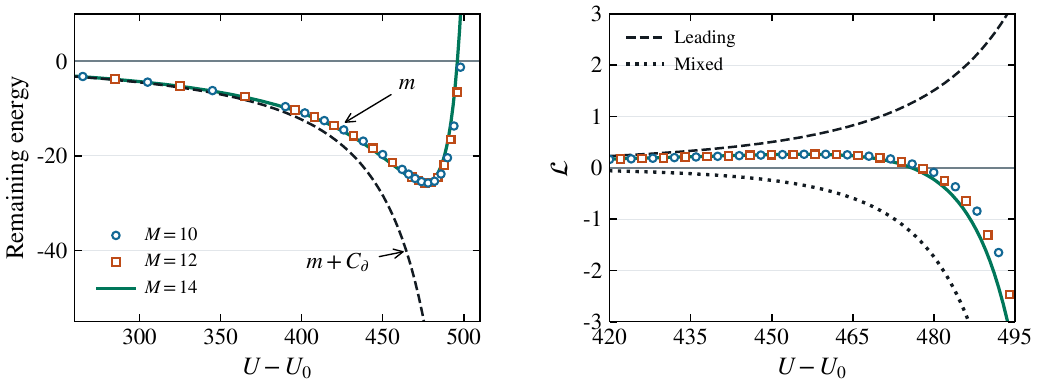}
\par\end{centering}
\caption{Energy and luminosity after the first zero $U_{0}$ of $m$. The circles,
squares and solid curves give $m$ on the left and $\mathcal{L}$
on the right for the three initial masses, with $\alpha_{\partial}=0$.
The dashed curve on the left shows $m+C_{\partial}$ for $M=14$ and
$\alpha_{\partial}=1$. On the right the dashed and dotted curves
give the leading term $\sum_{i}\Lambda_{i}p^{2}_{i}$ and the mixed
term $2\sum_{i}\Lambda_{i}p_{i}'s_{i}'$ for $M=14$. The total luminosity
also includes $3(j')^{2}/4$.\label{fig:energy}}
\end{figure}

Consider first the evolution with $\alpha_{\partial}=0$ (Fig. \ref{fig:energy}).
After $U_{0}$ the mixed term in \eqref{eq:lum} grows in magnitude
until it almost cancels the leading scalar contribution. At the zero
of the luminosity the two scalar terms are approximately $+1.26$
and $-1.26$ and the metric contribution is only $4.9\times10^{-5}$.
The mixed term then dominates, the luminosity becomes negative and
the remaining energy increases.

The energy $m$ reaches a minimum near $-25.7$ at $U-U_{0}\simeq478$,
477 and 476 for the three masses and returns to zero at $U-U_{0}\simeq498$,
498 and 496, respectively. Across the grids of Sec. V C the minima
of $m$ range from $-25.72$ to $-25.68$. The direct charge is less
well resolved in this interval. By the minimum the discrepancy between
$\mathcal{E}$ and $m$ reaches about 2.2 for $M=12$.

At late times $F_{\infty}$ grows monotonically and we can compare
the solutions at equal $F_{\infty}$. At $F_{\infty}=81920$ both
$\mathcal{E}$ and $m$ are about $1.0\times10^{12}$ in all three
evolutions. On the same cuts $C_{\partial}\simeq-1.5\times10^{12}$
for $\alpha_{\partial}=1$. With this choice both $\mathcal{E}+C_{\partial}$
and $m+C_{\partial}$ remain negative after their first zeros through
$F_{\infty}=2^{18}$. Both prescriptions give an interval of negative
energy. The choice of surface term affects how far the energy falls
and whether it becomes positive again.

\subsection{The minimum radius of the apparent horizon}

In the coordinates \eqref{eq:double} the outer marginally trapped
spheres on the apparent horizon satisfy $r_{v}=0$, $r_{u}<0$ and
$r_{uv}<0$. Let $u_{H}(v)$ be their outgoing coordinate and $r_{H}(v)=r(u_{H}(v),v)$
their areal radius. Differentiating the first condition along this
curve and evaluating the metric at fixed angles gives 
\begin{equation}
\frac{du_{H}}{dv}=-\frac{r_{vv}}{r_{uv}},\qquad\frac{dr_{H}}{dv}=r_{u}\frac{du_{H}}{dv},\qquad\left.\frac{ds^{2}}{dv^{2}}\right|_{H}=-e^{2\rho}\frac{du_{H}}{dv}\label{eq:hor}
\end{equation}
 where the subscript $H$ denotes evaluation on the apparent horizon.
Since $r_{u}<0$, the contracting branch is timelike and the expanding
branch spacelike. At a smooth minimum of $r_{H}$ there is a local
maximum of $u_{H}$.

We compare the three runs using the advanced time $T$ of \eqref{eq:clock}.
Associating a marginally trapped sphere with a cut of future null
infinity requires tracing its outgoing ray, since $T$ and $U$ label
different families of null rays. According to \eqref{eq:initial}
there are no marginally trapped spheres on the shell itself. The apparent
horizon forms to the future of the shell. The largest radii recorded
in the early interval $0<w<6000$ are $19.94$, $23.98$ and $27.99$
for $M=10$, 12 and 14, respectively.

\begin{figure}[htbp]
\centering
\begin{centering}
\includegraphics[width=1\linewidth]{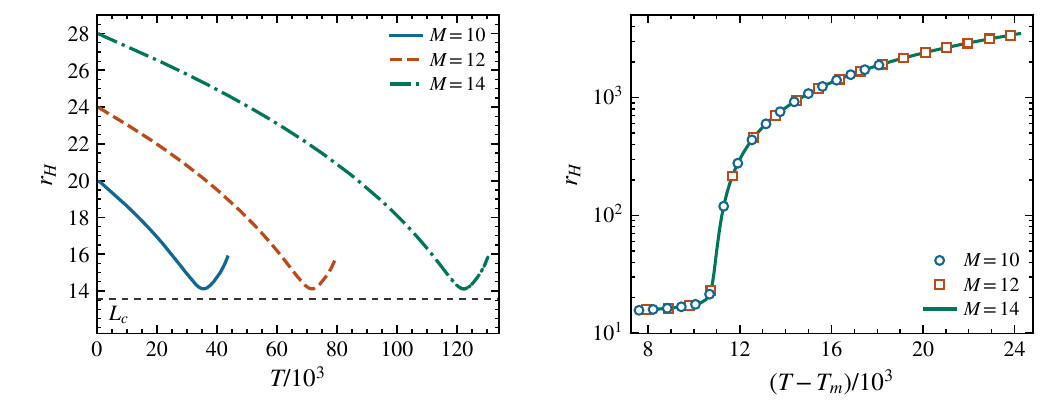}
\par\end{centering}
\caption{Apparent horizon following collapse. On the left we show the evolution
through $T_{m}+8000$. The horizontal dashed line marks the Schwarzschild
threshold $L_{c}=2M_{{\rm crit}}$ for the initial values of the fields.
On the right we measure time from the fitted minimum of each curve
and use a logarithmic scale for the radius. Symbols show a subset
of the data.\label{fig:horizon}}
\end{figure}

Small oscillations in $r_{H}$ near the reversal make it useful to
fit a smooth curve to the numerical data (Appendix \ref{app:minimum}).
Let $T_{m}$ and $r_{m}$ be the time and radius at the minimum of
the fitted curve. As $M$ increases from 10 to 14, $T_{m}$ increases
from $3.55\times10^{4}$ to $1.22\times10^{5}$, while $r_{m}$ stays
close to $14.12$ (Fig. \ref{fig:horizon}).

The difference between $r_{m}$ and $L_{c}$ is too large to be explained
by the variation of $D=a\Phi+8\pi f\chi$ during contraction. Replacing
$D_{0}$ in \eqref{eq:mcrit} by its local value at the minimum shifts
the critical radius by less than $0.003$ for each of the three initial
masses.

As the radius approaches $L_{c}$ from above, the decay rate of the
spherically symmetric gravitational mode goes to zero. The stress
tensor of the radiating state drives this mode. Its response can compensate
for the decrease in area due to Hawking emission while the corresponding
Schwarzschild black hole is still on the stable side of the threshold.

In Appendix \ref{app:minimum} we estimate the effect by expanding
the field equations about the static mode, keeping the first nonlinear
term in its amplitude. For the couplings \eqref{eq:parameters} and
critical value $p_{c}$ of $\mu_{2}r_{H}$, matching to the slowly
evaporating solution gives 
\begin{equation}
r_{m}\simeq2p_{c}\sqrt{-D_{0}}+0.502,\qquad p_{c}\simeq0.87616.\label{eq:minprediction}
\end{equation}
 The correction to $L_{c}$ follows from the radial equations without
a fit to the collapse data. For $D_{0}=-60$ we obtain $r_{m}\simeq14.075$.
The driven mode accounts for all but about $0.04$ of the observed
displacement of $0.54$ above the Schwarzschild threshold.

\subsection{The expanding branch}

At the end of the numerical evolutions the apparent horizon radii
are $1942$, $3399$ and $3487$ for $M=10$, 12 and 14, respectively.
The expansion is slow at first. Starting at the minimum it takes about
$1.06\times10^{4}$ units of $T$ to reach $r_{H}=20$, but only about
$4.1\times10^{3}$ more to reach $r_{H}=1000$. The time from the
minimum to $r_{H}=1000$ agrees within ten units of $T$ in the three
runs.

Near the minimum, oscillations in the numerical derivatives obscure
the sign of the apparent horizon slope at individual grid points.
At large radius a different difficulty arises. Successive values of
$u_{H}$ agree to machine precision. We order the crossings by the
index of the grid cell in $u$ and the fractional position of the
crossing within that cell. For $r_{H}\geq50$ every successive crossing
has larger $r_{H}$ and smaller $u_{H}$. By \eqref{eq:hor} the resolved
late branch is spacelike.

To test whether the apparent horizon approaches an outgoing null ray,
take $r_{H}$ as parameter on the expanding branch. Denote the squared
norm of the tangent to this curve at fixed angles by $g_{HH}$ and
the magnitude of the change in $u_{H}$ per unit radius by $\mathcal{Y}_{H}$.
From \eqref{eq:hor}, 
\begin{equation}
g_{HH}=-\frac{e^{2\rho}}{r_{u}\,dr_{H}/dv}\bigg|_{H},\qquad\mathcal{Y}_{H}=\left|\frac{du_{H}}{dr_{H}}\right|=\left.\frac{1}{|r_{u}|}\right|_{H}.\label{eq:hmeasure}
\end{equation}
 If $\Delta u$ is the width of the cell, we evaluate $\log\mathcal{Y}_{H}=\log\Delta u-\log|\Delta u\,r_{u}|$
directly from the stored logarithm and the derivative in cell coordinates.
This avoids differencing nearly equal values of $u_{H}$.

We fit $\mathcal{Y}_{H}$ to a power law $\mathcal{Y}_{H}\propto r^{-p}_{H}$
at large radius. Table \ref{tab:hor} gives the exponent $p$ together
with the expansion rate, $g_{HH}$ and the value $K_{H}$ of the Kretschmann
scalar $K=R_{abcd}R^{abcd}$ on the apparent horizon.

\begin{table}[htbp]
\centering
\begin{centering}
\begin{tabular}{rrrrr}
\toprule 
$M$ & $dr_{H}/dT$ & $10^{3}g_{HH}$ & $10^{4}K_{H}$ & $p$\tabularnewline
\midrule
10 & 0.2612 & 8.52 & 5.396 & 6.0132\tabularnewline
12 & 0.2611 & 8.54 & 5.398 & 6.0063\tabularnewline
14 & 0.2611 & 8.54 & 5.402 & 6.0063\tabularnewline
\bottomrule
\end{tabular}
\par\end{centering}
\caption{Expansion of the apparent horizon. In the interval $980\protect\leq r_{H}\protect\leq1020$
we give the slope of a linear fit to $r_{H}(T)$ and the medians of
$g_{HH}$ and $K_{H}$. We determine $p$ from a linear fit of $\log\mathcal{Y}_{H}$
against $\log r_{H}$ over $500\protect\leq r_{H}\protect\leq3000$,
ending at $1942$ for $M=10$.\label{tab:hor}}
\end{table}

The squared norm $g_{HH}$ decreases from about $0.033$ at $r_{H}=500$
to $0.0039$ at $r_{H}=1500$. The fitted exponent is close to the
prediction $p=6.00694$ of the similarity solution derived in Appendix
\ref{app:attractor}. For $M=14$ a fit over the shorter interval
$500\leq r_{H}\leq2000$ gives $p=6.0127$ on both grids, with $\Delta w=10$
and $9.5$. If the power law persists, the integral of $\mathcal{Y}_{H}$
converges since $p>1$. The spacelike apparent horizon then approaches
the outgoing null ray $u=u_{*}$ as $u_{H}$ decreases to $u_{*}$.

\subsection{Curvature on the apparent horizon}

Near the minimum the numerical oscillations prevent us from reliably
associating a particular sphere on the apparent horizon with the cut
$U=U_{0}$. We therefore use $r_{H}$ to compare the curvature on
the two branches at equal area. Consider a marginally trapped sphere.
Here $F=0$ and hence $m_{\mathrm{MS}}=r_{H}/2$ by \eqref{eq:ms}.
If we replace the geometry in the neighborhood of this sphere by a
Schwarzschild geometry of mass $\mu=r_{H}/2$ we obtain the adiabatic
estimate $K_{\mathrm{ad}}$ 
\begin{equation}
K_{\mathrm{ad}}=\left.\frac{48\mu^{2}}{r^{6}}\right|_{r=r_{H},\ \mu=r_{H}/2}=\frac{12}{r^{4}_{H}}.\label{eq:kad}
\end{equation}
 We use the measured $r_{H}$ in this comparison, independently of
the energy at infinity. In the coordinates of \eqref{eq:double} the
full expression on the apparent horizon is 
\begin{equation}
K_{H}=\frac{4}{r^{4}_{H}}+64\left.e^{-4\rho}\left[\rho^{2}_{uv}+\frac{r^{2}_{uv}+(r_{uu}-2\rho_{u}r_{u})r_{vv}}{r^{2}}\right]\right|_{r_{v}=0}.\label{eq:kh}
\end{equation}
 Only the first term is fixed by the area. We measure the fractional
excess by $K_{H}/K_{\mathrm{ad}}-1$.

\begin{figure}[htbp]
\centering
\begin{centering}
\includegraphics[width=1\linewidth]{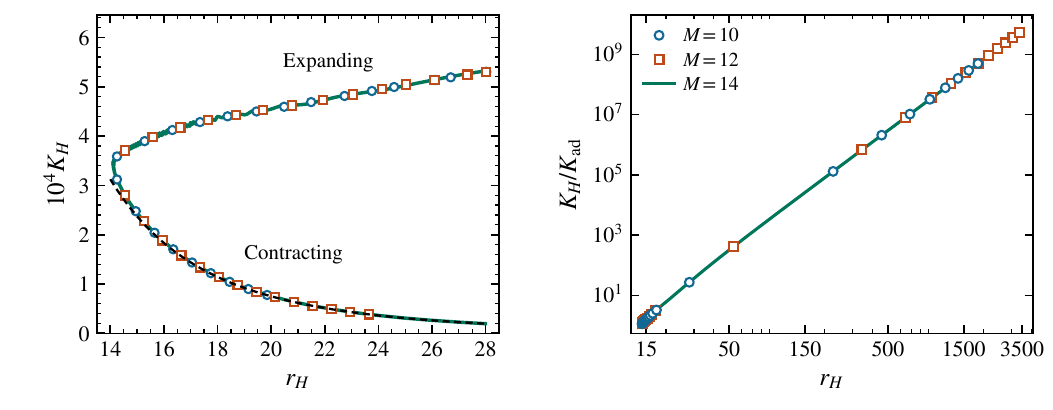}
\par\end{centering}
\caption{Curvature on the apparent horizon. On the left we compare the contracting
and expanding branches at equal radius. The black dashed line is the
Schwarzschild estimate $12/r^{4}_{H}$, close to the contracting branch.
The right panel gives the ratio to this estimate during expansion.
Symbols show a subset of the data.\label{fig:kh}}
\end{figure}

At the fitted minimum we find $K_{H}\simeq3.41\times10^{-4}$, about
13 percent above the adiabatic estimate in all three runs. The difference
between the branches is already appreciable at $r_{H}=15$. Taking
the median over $|r_{H}-15|<0.02$, we obtain $10^{4}K_{H}\simeq2.44$
during contraction and $3.82$ to $3.83$ during expansion, compared
with $2.37$ for Schwarzschild. Thus the same area corresponds to
quite different curvatures.

On the expanding branch $K_{H}$ rises to about $6.3\times10^{-4}$
and then decreases slowly. The large increase in the ratio in Fig.
\ref{fig:kh} is mainly due to the $r^{-4}_{H}$ falloff of the denominator.
Over the full interval covered by the simulations $K_{H}$ stays finite
even as $K_{H}/K_{\mathrm{ad}}$ grows by many orders of magnitude.

\subsection{The limiting Bondi time}

Convergence of $u_{H}$ to $u_{*}$ does not by itself imply a finite
limiting Bondi time. The Schwarzschild horizon in Kruskal coordinates
provides a familiar counterexample. We therefore study the arrival
times $U$ of escaping rays using \eqref{eq:extract}. We denote the
limit of $U(u)$ as $u$ approaches $u_{*}$ from below by $U_{*}$,
provided the limit exists.

At late times introduce the length $\ell=-p_{\Phi}/9$. Then \eqref{eq:linear}
gives $j=-2\ell$ and $F_{\infty}=1+2\ell'$, where a prime denotes
$d/dU$. Using $B_{1}'=M_{C}$ for the coefficient $B_{1}$ of $1/q$
in $r$, we obtain from \eqref{eq:Q} 
\begin{equation}
Q_{\Phi}''=\frac{9}{2}\ell B_{1}'.
\end{equation}
 Suppose the radial profiles of $r/\ell$ and $\Phi-z_{\Phi}$ approach
functions of $q/\ell$ as $\ell$ grows. In particular, take $B_{1}\simeq-A_{1}\ell^{2}$
and $Q_{\Phi}\simeq-P_{1}\ell^{2}$ for positive constants $A_{1}$
and $P_{1}$. Integrating once gives $Q_{\Phi}'\simeq-3A_{1}\ell^{3}$.
The resulting growth law, with rate coefficient $\kappa_{s}$, is
\begin{equation}
\ell'\simeq\kappa_{s}\ell^{2},\qquad\kappa_{s}=\frac{3A_{1}}{2P_{1}},\qquad F_{\infty}\simeq\frac{2}{\kappa_{s}(U_{*}-U)^{2}}.\label{eq:scaling}
\end{equation}
 In particular, the inverse square law for $F_{\infty}$ follows from
combining scalar transport with the metric equation under the assumed
scaling of the radial profiles.

To test this prediction without first estimating $U_{*}$, we follow
successive doublings of $F_{\infty}$. For each level $h$, let $U^{(h)}$
be the Bondi time at which $F_{\infty}$ first reaches $2^{h}$ and
put $\Delta_{h}=U^{(h)}-U^{(h-1)}$. We interpolate in $\log_{2}F_{\infty}$
to locate each crossing. The inverse square law predicts $\Delta_{h}/\Delta_{h-1}\to1/\sqrt{2}$.
In this section we sample the fields on the first computed cut with
$F_{\infty}\geq2^{h}$ and label it by $h$. We also use half-integer
levels to sample the intervals between doublings.

On the grids with 512 uniform intervals in $X_{c}$ we find $\Delta_{18}=0.00455$,
$0.00461$ and $0.00464$ for $M=10$, 12 and 14, respectively. The
ratios $\Delta_{18}/\Delta_{17}$ are $0.705$, $0.709$ and $0.710$.
Summing a geometric series with each of these ratios gives $U_{*}\simeq46\,858$,
$83\,088$ and $133\,821$, or about 535, 535 and 533 units of Bondi
time after $U_{0}$. These absolute times depend on the accuracy of
the earlier evolution. Over the doubling from $h=17$ to $h=18$ the
charge $\mathcal{E}$ increases by factors of $2.84$, $2.86$ and
$2.86$ in our prescription. The metric test is independent of the
choice of finite surface terms in the charge.

For $M=14$ we continue to $h=24$ with the same data at $q_{b}\simeq72\,391$.
We use both 1024 uniform intervals and a refined grid obtained by
subdividing each of the last 64 intervals next to infinity into eight,
giving 1472 intervals. On the refined grid $\Delta_{24}=0.000606$
and the last two ratios are $0.732$ and $0.704$. The scaling is
approximate. For example, $\ell'/\ell^{2}$ decreases from $0.0686$
at $h=10$ to $0.0622$ at $h=18$ and $0.0577$ at $h=24$. On the
four cuts $h=13,14,15,16$ logarithmic fits give $-B_{1}\propto\ell^{2.016}$
and $-Q_{\Phi}\propto\ell^{2.062}$.

It is important to distinguish Bondi time from the proper time of
a static observer at large radius. Taking the large radius limit first
gives $d\tau_{{\rm obs}}=\sqrt{F_{\infty}}\,dU$, whose integral diverges
logarithmically for the inverse square law \eqref{eq:scaling}. If
the ratios of successive doubling intervals tend to $1/\sqrt{2}$,
the intervals have a finite sum. The arrival times of the escaping
rays then approach a finite Bondi time $U_{*}$.

\subsection{Curvature seen in a parallel transported frame}

To compare tidal forces along different ingoing light rays we follow
Hawking and Stewart \citep{Hawking:1992ti} and use a common normalization
for the affine parameter $\lambda$. Let $k^{a}$ be the ingoing tangent
and $l^{a}$ the outgoing null vector. Let $e^{a},\bar{e}^{a}$ be
the unit vectors along the polar and azimuthal coordinates $\theta,\phi$,
respectively. In the metric $ds^{2}=-2Gdt\,dq+r^{2}d\Omega^{2}$ a
parallel transported frame along $q={\rm const.}$ is given by 
\begin{equation}
k^{a}=G^{-1}(\partial_{t})^{a},\quad l^{a}=(\partial_{q})^{a},\quad e^{a}=r^{-1}(\partial_{\theta})^{a},\quad\bar{e}^{a}=(r\sin\theta)^{-1}(\partial_{\phi})^{a}.
\end{equation}
 Here $k^{a}l_{a}=-1$, $d\lambda=Gdt$ and $k^{a}\partial_{a}U=(dq/dw)/A$
on $u=0$, tending to one as $q\to\infty$. We denote contractions
with these vectors by frame indices. The angular tidal curvature $\mathcal{T}$
is 
\begin{equation}
\mathcal{T}=R_{keke}=R_{abcd}k^{a}e^{b}k^{c}e^{d}=-\frac{1}{r}\frac{d^{2}r}{d\lambda^{2}}=-\frac{r_{tt}-(\partial_{t}\log G)r_{t}}{rG^{2}}.\label{eq:tide}
\end{equation}
 Taking the large radius limit on a fixed smooth cut gives $\lim_{q\to\infty}r\mathcal{T}=F_{\infty}'/2$.
The coefficient of the $1/r$ term can therefore become very large
even though the tidal force vanishes at infinity on each of these
cuts.

To follow the large tides we locate the radial maximum of $F$ on
each outgoing ray by local cubic interpolation in $X_{c}$. At this
common reference point we evaluate $r$, $\mathcal{T}$ and the Kretschmann
scalar $K$, without assuming that $\mathcal{T}$ is maximal there.
The first three rows of Table \ref{tab:tide} compare the three masses
at the same threshold. The remaining rows follow the maximum to larger
radii for $M=14$.

\begin{table}[htbp]
\centering
\begin{centering}
\begin{tabular}{rrrrr}
\toprule 
$M$ & $h$ & $r$ & $\mathcal{T}$ & $10^{8}K$\tabularnewline
\midrule
10 & 18 & 491288 & 3864 & 6.68\tabularnewline
12 & 18 & 495233 & 3875 & 6.64\tabularnewline
14 & 18 & 496481 & 3877 & 6.63\tabularnewline
\midrule
14 & 10 & 28785 & 16.7 & 8.58\tabularnewline
14 & 14 & 119702 & 255 & 7.53\tabularnewline
14 & 18 & 497185 & 3875 & 6.62\tabularnewline
14 & 20 & 1012730 & 15122 & 6.21\tabularnewline
14 & 22 & 2050774 & 59096 & 5.87\tabularnewline
14 & 24 & 4226646 & 232266 & 5.52\tabularnewline
\bottomrule
\end{tabular}
\par\end{centering}
\caption{Curvature at the radial maximum of $F$ on the first computed cut
past $F_{\infty}=2^{h}$. The upper block uses 512 uniform intervals
in $X_{c}$ and the lower block uses the refined grid. The repeated
entry for $M=14$, $h=18$ compares the two resolutions.\label{tab:tide}}
\end{table}

While the frame component $\mathcal{T}$ grows by four orders of magnitude,
$K$ decreases slowly. In the contraction giving $K$, $\mathcal{T}$
multiplies the small component $R_{lele}$. To estimate the duration
of the large tide, follow the ingoing ray through the maximum until
the cut labeled by $h+1$. The affine interval $\Delta\lambda$ is
the integral of $G/G_{\infty}$ over $U$ at fixed $q$. Using the
cuts $h$, $h+1/2$ and $h+1$ for quadratic quadrature, we obtain
$\mathcal{T}(\Delta\lambda)^{2}\simeq0.059$ for integer $h$ from
10 to 17 on the refined grid. This combination is invariant under
constant rescalings of $\lambda$. Indeed, writing $f_{r}$ for the
radial profile in $r=\ell f_{r}(q/\ell)$ and assuming a smooth positive
profile for $G/G_{\infty}$, \eqref{eq:scaling} gives $\mathcal{T}$
of order $(U_{*}-U)^{-2}$ in this region, while $\Delta\lambda$
is of order $U_{*}-U$.

\begin{figure}[htbp]
\centering
\begin{centering}
\includegraphics[width=1\linewidth]{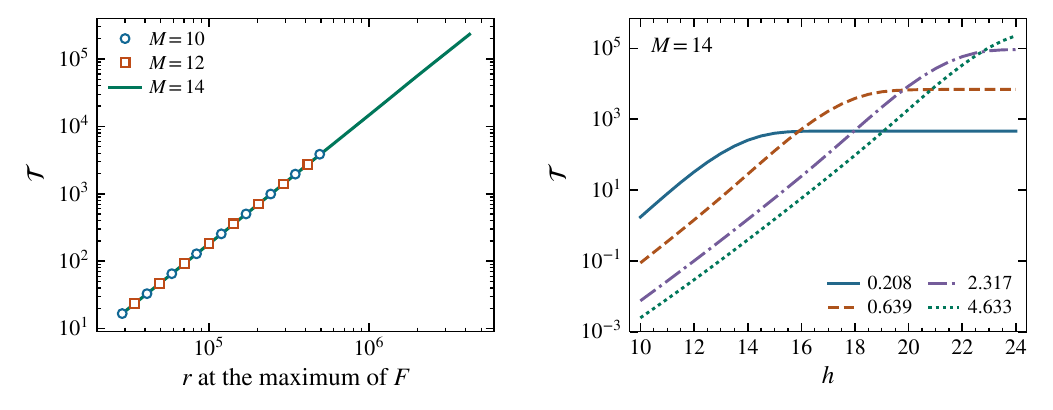}
\par\end{centering}
\caption{On the left, the tide at the outward moving maximum of $F$. On the
right, the tide on four individual ingoing rays for $M=14$. The numbers
give $q$ in units of $10^{6}$. Here and in Fig. \ref{fig:conformal}
we use 512 intervals for $M=10$ and 12 and the refined grid for $M=14$.
The two sets of symbols sample alternate half steps in $h$ so that
nearly coincident data can be distinguished.\label{fig:tides}}
\end{figure}

The moving maximum samples different ingoing rays. On the ray $q\simeq208\,226$
in Fig. \ref{fig:tides} the tide is $462.4$ at $h=18$ and $462.5$
at $h=24$. On the more distant ray $q\simeq4\,633\,026$ it rises
from 96 to $2.28\times10^{5}$ over the same interval. The tide has
nearly leveled off on the first ray and is still growing on the second.

We can put a lower bound on the largest tide encountered on a given
ray using only first derivatives of the metric. Put $W_{\lambda}=-dr/d\lambda=F/(2r_{q})$,
where $r_{q}$ is evaluated at fixed $t$. From \eqref{eq:tide} we
have $d(W^{2}_{\lambda})/d(r^{2})=-\mathcal{T}$. On a segment where
$r$ decreases from $r_{1}$ to $r_{2}$, let $W_{1}$ and $W_{2}$
be the corresponding values of $W_{\lambda}$. The mean value theorem
gives 
\begin{equation}
\max_{r_{2}\leq r\leq r_{1}}\mathcal{T}\ \geq\ \frac{W^{2}_{2}-W^{2}_{1}}{r^{2}_{1}-r^{2}_{2}}.\label{eq:tidalbound}
\end{equation}
 On the ray $q\simeq4\,633\,026$, with $X_{c}=1-4/256$, take the
two intersections with the cuts $h=22$ and $h=24$. At the sampled
points the radius decreases throughout the segment, as required for
the bound. On the refined grid it decreases from $4.38\times10^{6}$
to $3.73\times10^{6}$ and the right hand side of \eqref{eq:tidalbound}
is $131\,339$. The grid with 1024 uniform intervals gives $128\,003$.
Restarting the refined evolution at $h=16$ and halving the relative
step in $t$ changes this estimate by less than $0.02$ percent. The
variation between the two radial grids is about 2.5 percent, much
larger than the change under time step refinement.

Write $\mathcal{D}=-D=-\Phi/4-\chi/\sqrt{2}$ for the positive magnitude
of the Weyl coupling in this region. On the ingoing ray labeled by
$v$, let $\mathcal{D}_{\star}(v)$, $r_{*}(v)$ and $\mathcal{T}_{*}(v)$
denote the values of $\mathcal{D}$, $r$ and $\mathcal{T}$ where
the ray crosses $u=u_{*}$. At fixed $v$ the similarity solution
of Appendix \ref{app:attractor} is regular at the crossing, which
occurs at finite affine distance. With our common affine normalization,
\eqref{eq:tidallate} gives $r_{*}(v)\propto v$ and $\mathcal{T}_{*}(v)\propto v^{2}/\mathcal{D}^{2}_{\star}$
at large $v$.

Suppose this scaling persists and $\mathcal{D}_{\star}/v\to0$. For
any prescribed tidal curvature $\mathcal{T}_{c}>0$ and radius $R_{c}>0$,
a sufficiently late ingoing ray has $\mathcal{T}_{*}(v)>\mathcal{T}_{c}$
and $r_{*}(v)>R_{c}$. By continuity both inequalities already hold
just before the crossing, where outgoing light can still escape to
infinity. The tidal curvature remains finite at each crossing but
grows without bound as the crossing radius tends to infinity.

\subsection{The Ricci tensor and the quantum stress tensor}

To assess the importance of the quantum stress in the region of large
tides, first fix an outgoing ray reaching a regular cut of future
null infinity. Write $R_{ee}=R_{ab}e^{a}e^{b}$ and similarly for
the other frame components of the Ricci tensor. In the metric \eqref{eq:bondi}
one finds 
\begin{equation}
R_{ee}=\frac{1-F}{r^{2}}-\frac{\partial_{r}(JF)}{rJ}=\frac{1-F_{\infty}}{r^{2}}+O(r^{-3}).\label{eq:angularricci}
\end{equation}
 Also $R_{kk}=2\mathcal{T}=F_{\infty}'/r+O(r^{-2})$, $R_{ll}=O(r^{-3})$
and $R_{kl}=R_{ee}-R_{4}/2$, where $R_{4}$ is the four-dimensional
Ricci scalar. Thus all the components of the Ricci tensor in this
frame, and hence of the induced quantum stress tensor, vanish as $r\to\infty$
at fixed $U<U_{*}$. This limit is nonuniform. In particular, the
coefficient of $r^{-2}$ in \eqref{eq:angularricci} grows without
bound in magnitude as $U$ approaches $U_{*}$ if \eqref{eq:scaling}
persists.

At finite radius on the same ray compare the angular components $R_{\Omega}$
and $C_{\Omega}$ of the Riemann and Weyl tensors. With $\eta=R_{\gamma}+2$
as in the spherical reduction, we have 
\begin{equation}
R_{\Omega}=R_{e\bar{e}e\bar{e}}=\frac{1-F}{r^{2}},\qquad C_{\Omega}=C_{e\bar{e}e\bar{e}}=\frac{\eta}{6r^{2}}.\label{eq:angularcurv}
\end{equation}
 The difference measures the transverse pressure $p_{\perp}=\langle T_{ab}\rangle e^{a}e^{b}$.
The decomposition of the Riemann tensor and \eqref{eq:trace} give
\begin{equation}
R_{\Omega}-C_{\Omega}=R_{ee}-\frac{R_{4}}{6}=8\pi p_{\perp}+\frac{R_{4}}{3}.\label{eq:transversepressure}
\end{equation}
 Equation \eqref{eq:angularcurv} gives $m_{W}=r^{3}C_{\Omega}/2=r\eta/12$,
the Weyl mass introduced in Sec. V A. If the Ricci tensor vanished,
the induced stress tensor would vanish as well and $R_{\Omega}=C_{\Omega}$,
so that $m_{W}=m_{\mathrm{MS}}$. On a regular cut $m_{W}$ tends
to the Weyl coefficient $M_{C}$ of Sec. VI, since $\eta=12M_{C}/r+\cdots$.
This limit also differs in general from the energy \eqref{eq:charge}.

In the similarity solution of Appendix \ref{app:attractor} the leading
terms in $R_{4}$ and in the trace of the induced stress tensor vanish.
The angular Ricci curvature and transverse pressure survive at this
order. To quantify their effect we use the coordinates of \eqref{eq:similarity}.
Let $L$ be the radius where an ingoing ray crosses $u=u_{*}$ and
$L_{0}$ a fixed reference length. We label the ray by $\tau=\log(L/L_{0})$.
The dimensionless coordinate $s$ increases outwards along the ray
from $s=0$ at the crossing. The metric function $P(s)$ determines
the outgoing null rays by $ds/d\tau=P(s)/2$. With $P'(0)=dP/ds|_{s=0}$
the prediction at the crossing is 
\begin{equation}
\frac{C_{\Omega}}{R_{\Omega}}=\frac{m_{W}}{m_{\mathrm{MS}}}\simeq-\frac{P'(0)+2}{2}=-6.00694.\label{eq:angularprediction}
\end{equation}
 The angular Weyl and Riemann curvatures thus have opposite signs.

We compare the three masses at $r=10^{4}$ on the cuts $h=18$. Interpolating
the curvature components in $r$ on the grids with 512 intervals gives
$C_{\Omega}/R_{\Omega}=-5.985$, $-5.977$ and $-5.965$ in order
of increasing mass. On the refined grid for $M=14$ the ratio is $-5.987$.
At this point we obtain 
\begin{equation}
R_{ee}\simeq-2.38\times10^{-3},\qquad R_{4}\simeq-2.0\times10^{-6},\qquad p_{\perp}\simeq-9.48\times10^{-5}.\label{eq:transversevalue}
\end{equation}
 We infer the pressure from the geometry using \eqref{eq:trace}.
Despite its small trace, the quantum stress contributes at leading
order to the angular curvature in the region of large tides.

\subsection{The endpoint of future null infinity}

We next examine the regularity of the conformal boundary at $U_{*}$.
Let $\bar{g}_{ab}=x^{2}g_{ab}$ with $x=1/r$, and denote its covariant
derivative by $\bar{\nabla}$. The symmetry spheres have unit radius.
At $x=0$ the generator $n=\partial_{U}$ and transverse null vector
$N=\partial_{x}$ obey $\bar{g}(n,N)=1$. Both are parallel transported
along the generator. The transverse component of the Hessian of $x$
is 
\begin{equation}
\left.N^{a}N^{b}\bar{\nabla}_{a}\bar{\nabla}_{b}x\right|_{x=0}=-\left.\partial_{x}\log J\right|_{x=0}=-j=2\ell.\label{eq:nullhessian}
\end{equation}
 By \eqref{eq:linear} its derivative with respect to $U$ is $F_{\infty}-1$.
Thus the transverse Hessian diverges if $\int^{U}_{0}[F_{\infty}(\widetilde{U})-1]\,d\widetilde{U}$
diverges as $U\to U_{*}$, as it does for \eqref{eq:scaling}.

Suppose a change of conformal factor to $\Omega$ gave a regular spherical
cut at $U_{*}$ in the metric $\hat{g}_{ab}=\Omega^{2}g_{ab}$. The
radius $\hat{r}=\Omega r$ of the symmetry spheres would be regular
and nonzero at the cut. Then $x=\Omega/\hat{r}$ and $\bar{g}_{ab}=\hat{r}^{-2}\hat{g}_{ab}$
would be regular as well. The divergence in \eqref{eq:nullhessian}
precludes such a twice continuously differentiable extension of the
metric and conformal factor. The symmetry spheres cannot shrink to
a regular vertex either. Let $\hat{\lambda}$ be an affine parameter
along the generators in the new metric. Then $d\hat{\lambda}\propto\hat{r}^{2}dU$.
At a regular vertex $\hat{\lambda}=\hat{\lambda}_{0}$ the transverse
separation of neighboring generators, proportional to $\hat{r}$,
vanishes linearly in $\hat{\lambda}_{0}-\hat{\lambda}$. This would
require an infinite range of $U$, since the integral of $d\hat{\lambda}/\hat{r}^{2}$
diverges at the vertex.

There is an independent indication in the Weyl tensor squared, denoted
by $\bar{C}^{2}$ in the conformal metric. It vanishes at $x=0$ on
each regular cut since $\bar{C}^{2}=\eta^{2}/3$ and $\eta=0$ there.
To approach the endpoint from the interior we instead let $L$ increase
at fixed $s>0$ on the escaping side of the limiting ray. In the similarity
solution \eqref{eq:similarity}, with $P''=d^{2}P/ds^{2}$, we have
\begin{equation}
\bar{C}^{2}=r^{4}C^{2}=\frac{1}{3}\left(2-\frac{L^{2}P''(s)}{\mathcal{D}_{\star}}\right)^{2}.\label{eq:confweyl}
\end{equation}
 At fixed $s>0$ with $P''(s)\ne0$ this grows without bound as $L^{2}/\mathcal{D}_{\star}$
increases. The physical $C^{2}$ remains finite in this approximation.

\begin{figure}[htbp]
\centering
\begin{centering}
\includegraphics[width=1\linewidth]{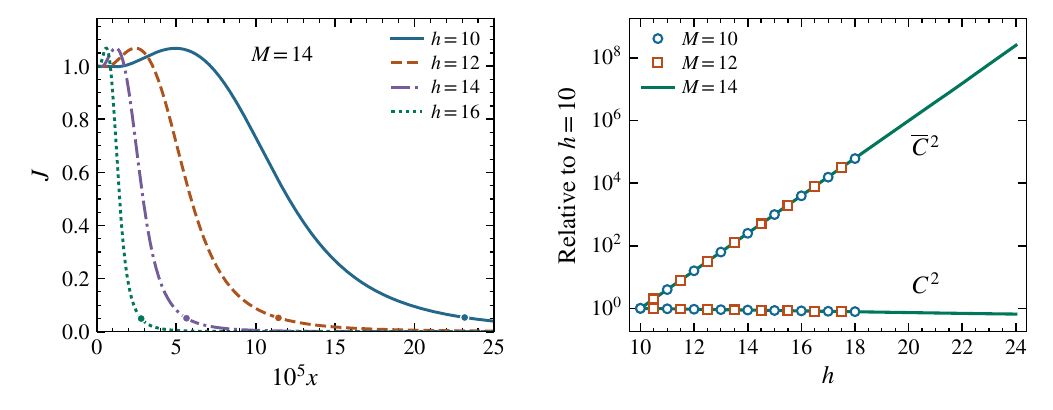}
\par\end{centering}
\caption{On the left we plot $J$ against inverse radius $x=1/r$ for $M=14$.
Every cut has $J=1$ at $x=0$. The dots mark $r=50\ell$. On the
right we evaluate the physical and conformal Weyl contractions on
these spheres for each mass, dividing each contraction by its value
at $h=10$.\label{fig:conformal}}
\end{figure}

The spheres $r=50\ell$ move to larger radius as $U$ increases. On
the refined grid for $M=14$, $r$ grows from $4318$ at $h=10$ to
$6.03\times10^{5}$ at $h=24$. The physical $C^{2}$ decreases from
$5.29\times10^{-5}$ to $3.48\times10^{-5}$, whereas $\bar{C}^{2}$
grows by a factor of $2.50\times10^{8}$ (Fig. \ref{fig:conformal}).
To compare masses we fit $\log\bar{C}^{2}$ against $\log F_{\infty}$
on the 17 cuts $h=10,10.5,\ldots,18$. The slopes are $1.986$, $1.989$
and $1.989$ for $M=10$, 12 and 14 on the grids with 512 intervals.
The refined grid gives $1.991$ for $M=14$.

The integrated squared Weyl curvature is independent of the conformal
frame since $C^{2}\sqrt{-g}=\bar{C}^{2}\sqrt{-\bar{g}}$ in four dimensions.
Integrating over all angles and a fixed band $0<s_{1}<s<s_{2}$ on
the escaping side, \eqref{eq:confweyl} gives to leading order 
\begin{equation}
\int C^{2}\sqrt{-g}\,d^{4}x\simeq\frac{4\pi}{3}\int\frac{L^{2}}{\mathcal{D}_{\star}}\,d\tau\int^{s_{2}}_{s_{1}}[P''(s)]^{2}\,ds.\label{eq:weylvolume}
\end{equation}
 For a band in which $P''$ is nonzero somewhere, the integral diverges
if the scaling persists to arbitrarily large $L$ with $L^{2}/\mathcal{D}_{\star}\to\infty$.
As a numerical check we integrate $4\pi Jr^{2}C^{2}$ in $r$ from
$50\ell$ to $100\ell$ and then in $U$ over one doubling, again
using the intermediate half step. For $M=14$ on the refined grid
the result grows from $2.5\times10^{6}$ between $h=10$ and 11 to
$1.8\times10^{10}$ between $h=23$ and 24. The corresponding Bondi
time intervals decrease from about $0.051$ to $0.00061$. The numerical
band provides a test of the growth without requiring a precise identification
of its edges with constant values of $s$.

If the scaling persists, neither a regular spherical cut nor a regular
vertex is possible at $U_{*}$. Future null infinity then has a singular
endpoint at finite Bondi time.

\section{Discussion}

We have computed the back-reaction of Hawking radiation in anomaly
induced gravity with the leading conformally invariant correction.
Starting with the collapse of a spherical null shell, we solve the
full nonlinear fourth-order equations for the metric and both auxiliary
fields. To our knowledge this is the first numerical calculation in
a generally covariant four-dimensional theory to follow the remaining
energy at future null infinity down to the Planck scale and through
zero.

For over fifty years the standard estimate of the evaporation time
has rested on applying the stationary Hawking luminosity \citep{HAWKING_1974,Hawking1975,page}
to a slowly varying mass \citep{Bardeen:1981thermal,delRio:2026evaporation}.
Parentani and Piran \citep{Parentani:1994internal} recovered the
inverse square law from the recession of the apparent horizon using
a two-dimensional quantum stress tensor. In our earlier four-dimensional
calculation \citep{Lowe:2026kvi} the apparent horizon eventually
began to expand, making an independent measure of the energy loss
essential.

The finite energy derived in Sec. IV allows us to test the adiabatic
approximation directly at future null infinity. Without assuming a
mass loss law we find good agreement with $\mathcal{L}=A_{\mathrm{H}}/m^{2}$
through most of the evaporation. As $m$ decreases, the luminosity
rises above the adiabatic prediction. The fractional excess at fixed
$m$ is nearly the same in all three solutions. For $0<m\lesssim1.6$
the luminosity continues to rise but falls below $A_{\mathrm{H}}/m^{2}$.
While the adiabatic expression diverges as $m\to0$, the luminosity
remains finite and positive as $m$ passes through zero.

A thunderpop \citep{Russo:1992ax} could terminate the evaporation
at the first zero of the remaining energy. Both auxiliary fields vary
along this outgoing ray, precluding a direct junction to flat space
with constant fields across an ordinary shock. In Sec. VI we find
numerical evidence for a transition of finite duration in which the
radiation ceases and the large radius exterior becomes flat. The additional
matter in these examples violates the null energy condition.

For completeness we have continued the evaporation without additional
matter. The remaining energy becomes negative in our prescription.
The choice of surface term affects its late time sign but leaves the
geometry unchanged. At fixed couplings and initial state the apparent
horizon exhibits a striking universality. The time of the bounce depends
strongly on the initial mass, yet the minimum radius hardly varies.
When we measure advanced time from the bounce the three curves for
$r_{H}$ nearly coincide (Fig. \ref{fig:horizon}).

The expanding apparent horizon is spacelike and approaches an outgoing
null ray in the similarity solution of Appendix \ref{app:attractor}.
The tidal curvature is finite at each crossing by an ingoing null
geodesic. If the observed scaling persists and $\mathcal{D}_{\star}/v\to0$,
the tidal curvature grows without bound as the crossing radius tends
to infinity. Future null infinity would then end at finite Bondi time
in an asymptotically null thunderbolt \citep{Hawking:1992ti}.
\begin{acknowledgments}
We used ChatGPT to assist with numerical implementation, analytical
calculations, data analysis and manuscript preparation. The authors
directed the investigation and assume full responsibility for the
results and their interpretation.
\end{acknowledgments}

\appendix

\section{The minimum of the apparent horizon\label{app:minimum}}

The critical Schwarzschild horizon radius $L_{c}$ marks the onset
of the spherical spin-two instability \citep{Lu:2017kzi,Brito:2013wya}.
Equation \eqref{eq:mcrit} of Sec. III C gives $L_{c}=2M_{\mathrm{crit}}=2p_{c}\sqrt{-D_{0}}\simeq13.573$
for $p_{c}\simeq0.87616$ and $D_{0}=-60$.

For a slowly evaporating hole with the parameters \eqref{eq:parameters}
we find $r_{m}\simeq L_{c}+0.502\simeq14.075$. As $r_{H}$ approaches
$L_{c}$ from above, the mode decays more slowly and responds more
strongly to the quantum stress. We measure the resulting deformation
by 
\begin{equation}
\delta_{H}=r_{H}\left.\frac{\partial F}{\partial r}\right|_{v,H}-1=-4r_{H}e^{-2\rho}r_{uv}\big|_{H}-1,\label{eq:deform}
\end{equation}
 where $F$ is defined in \eqref{eq:ms}. For any Schwarzschild solution
we have $\delta_{H}=0$. In terms of the advanced time $T=2AM(v-1)$
the constraint on the apparent horizon near $L_{c}$ gives, to leading
order, 
\begin{equation}
\frac{dr_{H}}{dT}\simeq-2\mathcal{L}_{\mathrm{H}}(L_{c}/2)+\frac{L_{c}}{p^{2}_{c}}\frac{d\delta_{H}}{dT}.\label{eq:minconstraint}
\end{equation}
 The first term gives the usual contraction due to Hawking emission.
The apparent horizon reaches its minimum when the growth of the deformation
just compensates for this contraction.

We expand the field equations in $1/L_{c}$ with $r_{H}-L_{c}$ of
order unity in Planck units. To this order we can evaluate the quantum
stress near the Schwarzschild horizon using the radiating state on
the fixed background \citep{Liu:2025xfu}. Projecting the equations
onto the static mode, regular there and decaying at large radius,
gives an evolution equation for its amplitude. The linear response
alone gives no reversal at finite time. The term quadratic in the
amplitude enters at the same order as the quantum stress and allows
the apparent horizon to turn around.

Matching to the slowly evaporating solution fixes the amplitude up
to a translation in $T$. Thus the initial mass affects the time of
the minimum while the predicted radius \eqref{eq:minprediction} is
the same for all three masses.

\begin{figure}[htbp]
\centering
\begin{centering}
\includegraphics[width=1\linewidth]{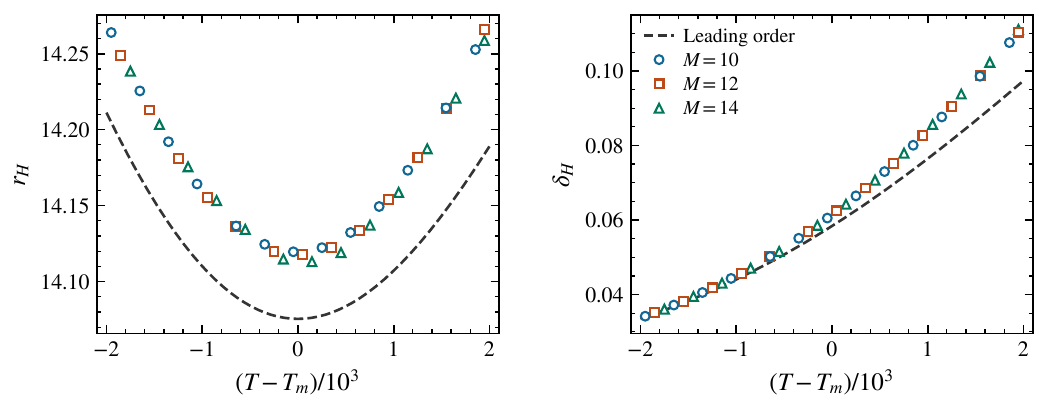}
\par\end{centering}
\caption{The deformation of the apparent horizon continues to grow through
the minimum of $r_{H}$. Dashed curves give the leading prediction
for $D_{0}=-60$. Symbols show selected medians in bins of width $100$
in $T$. Only the time origins have been shifted to align the minima.\label{fig:minimum}}
\end{figure}

Figure \ref{fig:minimum} compares the predicted evolution of $r_{H}$
and $\delta_{H}$ with the numerical solutions. To locate the minimum
in the presence of small oscillations we fit a quadratic in $T$ to
$r_{H}$ over $|w-w_{{\rm fit}}|\leq1000$, with $w_{{\rm fit}}=39200$,
$79150$ and $135100$ for $M=10$, 12 and 14, respectively. The vertex
gives $(T_{m},r_{m})$ and the second derivative gives the acceleration
$a_{m}$. We fit separate quadratics to $\delta_{H}$, $\mathcal{D}_{H}$
and $K_{H}$ over the same interval and evaluate them at $T_{m}$.
The small difference between the two estimates of the minimum radius
for $M=10$ in Tables \ref{tab:radius} and \ref{tab:minmesh} is
due to the different fit intervals.

\begin{table}[htbp]
\centering
\begin{centering}
\begin{tabular}{rrrrrrr}
\toprule 
$M$ & $\Delta w$ & $T_{m}$ & $r_{m}$ & $10^{8}a_{m}$ & $\delta_{H}(T_{m})$ & $L^{3}_{c}(d\delta_{H}/dT)_{T_{m}}$\tabularnewline
\midrule
10 & 10 & 35540 & 14.1195 & 8.23 & 0.06145 & 0.04845\tabularnewline
12 & 10 & 71658 & 14.1178 & 8.30 & 0.06144 & 0.04842\tabularnewline
14 & 10 & 122285 & 14.1173 & 8.54 & 0.06147 & 0.04848\tabularnewline
14 & 9.5 & 122292 & 14.1176 & 8.15 & 0.06145 & 0.04847\tabularnewline
\midrule
Leading order & $\cdots$ & $\cdots$ & 14.075 & 6.79 & 0.05837 & 0.04073\tabularnewline
\bottomrule
\end{tabular}
\par\end{centering}
\caption{Comparison of the numerical solutions with the leading prediction
for $\Phi_{0}=-240$ and $\chi_{0}=0$. The spacing in $w$ near the
minimum is $\Delta w$. The first three runs are shown in Fig. \ref{fig:minimum}.
The last column gives the scaled rate of change of the deformation
at the minimum.\label{tab:minmesh}}
\end{table}

The smallest individual values of $r_{H}$ in the four runs in Table
\ref{tab:minmesh} are $14.119$, $14.117$, $14.105$ and $14.111$,
respectively. Halving the fit interval changes $r_{m}$ by less than
$0.001$ in every run. The acceleration is more sensitive to the oscillations.
For $M=14$ the same change moves $10^{8}a_{m}$ from $8.54$ to $7.35$
for $\Delta w=10$ and from $8.15$ to $9.56$ for $\Delta w=9.5$.

At the minimum the predicted deformation and its growth rate fall
short of the numerical values by about five and sixteen percent, respectively.
The radius shows little dependence on the initial mass. As $M$ increases
from 10 to 14, $T_{m}$ more than triples while $r_{m}$ changes by
less than $0.003$. With no parameters fitted to the collapse data,
the calculation accounts for about $92$ percent of the displacement
of the minimum above $L_{c}$.

\section{The expanding solution and its stability\label{app:attractor}}

\begin{figure}[htbp]
\centering
\begin{centering}
\includegraphics[width=1\linewidth]{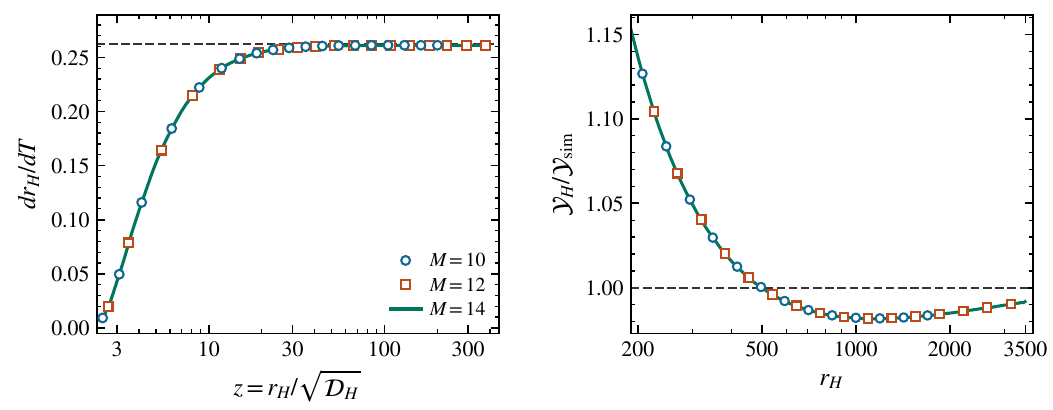}
\par\end{centering}
\caption{The left panel shows median speeds in bins of width $0.018$ in $\log z$,
where $z=r_{H}/\sqrt{\mathcal{D}_{H}}$. The minima lie at $z\simeq1.82$.
At $z=3$ the speeds are $0.0434$, $0.0433$ and $0.0437$ for $M=10$,
12 and 14, respectively. At $z=10$ all three give $0.231$. On the
right we use $\mathcal{Y}_{{\rm sim}}=\mathcal{Y}_{H}(500)(r_{H}/500)^{-6.00694}$.
The dashed lines show the predictions \eqref{eq:alphasim}.\label{fig:attractor}}
\end{figure}

At large radius all three apparent horizons approach a common expansion
speed (Fig. \ref{fig:attractor}). We seek a similarity solution for
$1\ll\mathcal{D}_{H}\ll r^{2}_{H}$, where $\mathcal{D}=-\Phi/4-\chi/\sqrt{2}$.
Subscripts $H$ and $\star$ refer to the apparent horizon and the
limiting outgoing ray $u=u_{*}$, respectively.

Let $L$ be the radius where an ingoing ray crosses $u=u_{*}$. We
label it by $\tau=\log(L/L_{0})$ for a fixed length $L_{0}$. The
coordinate $s$ increases outwards from zero at the crossing. Assuming
smooth variation on the scale $\sqrt{\mathcal{D}_{\star}}$, we neglect
the intrinsic curvature of the spheres and hold the Weyl coupling
fixed to leading order in \eqref{eq:reduced}. We retain both scalar
kinetic terms. The fields $\boldsymbol{\psi}=(\Phi,\chi)$ obey the
same homogeneous equation at this order. We take 
\begin{align}
\gamma_{AB}dy^{A}dy^{B} & =\frac{\mathcal{D}_{\star}}{L^{2}}(2\,d\tau\,ds-P(s)d\tau^{2}),\qquad r=LX(s),\nonumber \\
\boldsymbol{\psi} & =\boldsymbol{\psi}_{{\rm ref}}+\sqrt{\mathcal{D}_{\star}}\,\boldsymbol{n}\,[\beta\tau+h_{{\rm sim}}(s)].\label{eq:similarity}
\end{align}
 Here $\boldsymbol{\psi}_{{\rm ref}}$ denotes the fields at $\tau=s=0$.
The constant direction $\boldsymbol{n}$ in field space satisfies
$8\pi(n^{2}_{\chi}-n^{2}_{\Phi}/12)=1$. Primes denote derivatives
with respect to $s$.

We solve by collocation, imposing regularity at $s=0$ with $X(0)=1$
and $P(0)=h_{{\rm sim}}(0)=0$. Matching to the weakly curved exterior
requires $X\to X_{\infty}$, $P'\to2$ and $Ph_{{\rm sim}}'\to-2\beta$.
For $n_{\Phi}>0$ we find $\beta=-8.62637$, $X_{\infty}=1.67428$
and $P'(0)=10.01388$. The first zero of $X+PX'/2$ inwards from $s=0$
locates the apparent horizon at $s_{H}=-9.45442$ with $X_{H}=X(s_{H})=0.879249$.

For the advanced time $T$ of \eqref{eq:clock}, exterior matching
gives $X_{\infty}\,dL/dT=1/2$. Tracing outgoing rays $ds/d\tau=P/2$
back from $s_{H}$ towards $s=0$ gives $u_{H}-u_{*}\propto r^{-P'(0)/2}_{H}$.
For the speed and the exponent in $\mathcal{Y}_{H}=|du_{H}/dr_{H}|\propto r^{-p}_{H}$
we obtain 
\begin{equation}
\frac{dr_{H}}{dT}=\frac{X_{H}}{2X_{\infty}}=0.262574,\qquad p=1+\frac{P'(0)}{2}=6.00694.\label{eq:alphasim}
\end{equation}

\begin{table}[htbp]
\centering
\begin{centering}
\begin{tabular}{lrrrr}
\toprule 
Quantity & Leading order & $M=10$ & $M=12$ & $M=14$\tabularnewline
\midrule
$dr_{H}/dT$ & 0.262574 & 0.2612 & 0.2611 & 0.2611\tabularnewline
$p$ & 6.00694 & 6.0132 & 6.0063 & 6.0063\tabularnewline
$K_{H}\mathcal{D}^{2}_{H}$ & 2.94249 & 3.051 & 3.051 & 3.050\tabularnewline
$r^{2}_{H}\sqrt{K_{H}}\,g_{HH}$ & 198.6 & 198.2 & 198.2 & 198.2\tabularnewline
\bottomrule
\end{tabular}
\par\end{centering}
\caption{The first two rows compare \eqref{eq:alphasim} with the fits in Table
\ref{tab:hor}. The last two compare the predictions for $\mathcal{D}_{H}\simeq\mathcal{D}_{\star}$
with the medians over $980\protect\leq r_{H}\protect\leq1020$.\label{tab:simtests}}
\end{table}

Table \ref{tab:simtests} shows agreement to within one percent in
speed and four percent in $K_{H}\mathcal{D}^{2}_{H}$. Since $P(s_{H})=-149.73$,
the apparent horizon is spacelike with $g_{HH}=-\mathcal{D}_{\star}P(s_{H})X^{2}_{H}/r^{2}_{H}\to0$.
Eliminating $\mathcal{D}_{\star}$ in the last row gives agreement
to within $0.3$ percent.

\subsection{Linear stability}

We consider smooth spherical perturbations proportional to $e^{\lambda_{{\rm mode}}\tau}$
at fixed $\mathcal{D}_{\star}$. The scalar perturbation orthogonal
to $\boldsymbol{n}$ decouples from the metric. We impose regularity
at $s=0$. At $s=8000$ we match to the asymptotic solution with no
growing radial metric mode or incoming scalar radiation, retaining
the first subleading terms.

For $0.001\leq\mathrm{Re}\,\lambda_{{\rm mode}}\leq80$ and $|\mathrm{Im}\,\lambda_{{\rm mode}}|\leq80$
we find only the coordinate mode $\lambda_{{\rm mode}}=P'(0)/2=5.00694$.
It shifts the reference ray and leaves the normalized speed unchanged.
With the same matching condition, extending the search to $\mathrm{Re}\,\lambda_{{\rm mode}}=-0.95$
adds only a neutral change of $\boldsymbol{n}$ that leaves the stress
unchanged.

Continuing farther into the damped region gives a candidate pair at
$-1.19\pm0.96i$. Imposing the limiting conditions directly at $s=8000$
without the subleading terms gives $-0.90\pm0.97i$. A Chebyshev calculation
with 88 points confirms the count of growing coupled modes with $|\lambda_{{\rm mode}}|<25$.
The absence of a growing physical mode in the range searched supports
attraction to a common expanding geometry.

\subsection{Curvature on the limiting characteristic}

At $s=0$ the stress tensor is traceless to leading order and $8\pi\mathcal{D}_{\star}p_{\perp}\simeq-[P'(0)+4]X'(0)=-0.19282$.
On the nearby cut $h=18$ at the point in \eqref{eq:transversevalue}
we find $8\pi\mathcal{D}p_{\perp}=-0.1962$.

On $u=u_{*}$ the physical and conformal affine parameters grow as
$r^{p-1}$ and $r^{p-3}$. For the conformal parameter $\bar{\lambda}_{{\rm out}}$
the slope of $\log(d\bar{\lambda}_{{\rm out}}/dr)$ against $\log r$
is thus $p-4=2.007$. Fits over $5000\leq r\leq30000$ at $h=18$
give $2.035$, $2.033$ and $2.028$ on grids with 512 intervals.
The refined $M=14$ grid gives $2.037$ at both $h=18$ and $h=24$.
The similarity solution gives infinite affine length along the limiting
ray in both metrics.

An ingoing ray of fixed $q$ crosses $u=u_{*}$ at finite affine distance.
With the normalization of Sec. VII F, $d\lambda=-\mathcal{N}X^{2}ds$
where $\mathcal{N}=\mathcal{D}_{\star}\,d\tau/dq\simeq\mathcal{D}_{\star}/(X_{\infty}L)$.
The tide \eqref{eq:tide} at the crossing is 
\begin{equation}
\mathcal{T}_{*}(v)=\frac{2X'(0)^{2}-X''(0)}{\mathcal{N}^{2}}\simeq1.84817\times10^{-4}\left(\frac{X_{\infty}L}{\mathcal{D}_{\star}}\right)^{2}.\label{eq:tidallate}
\end{equation}
 The tide is finite on each such ray. Since $X_{\infty}L\sim AM(v-1)$,
there is no common bound if the scaling persists and $\mathcal{D}_{\star}/v\to0$.
By continuity, both the tide and the radius exceed any prescribed
thresholds on sufficiently late rays even before they cross $u=u_{*}$.

\bibliographystyle{utcaps}
\bibliography{evaporation}

\end{document}